\documentclass[11pt,a4paper]{article}

\usepackage[T1]{fontenc}
\usepackage{lmodern}
\usepackage[margin=1in]{geometry}
\usepackage{amsmath}
\usepackage{amssymb}
\usepackage{dsfont}
\usepackage{graphicx}
\usepackage{booktabs}
\usepackage{threeparttable}
\usepackage{pdflscape}
\usepackage{setspace}
\usepackage{xcolor}
\usepackage{orcidlink}
\definecolor{citeblue}{rgb}{0.05,0.25,0.65}
\hypersetup{colorlinks, citecolor=citeblue, linkcolor=black,
  urlcolor=black}
\hypersetup{pdftitle={Seasonal and storage-dependent risk premia in Henry Hub natural gas futures},
  pdfauthor={}, pdfsubject={}, pdfkeywords={}}
\ifdefined\pdfinfoomitdate \pdfinfoomitdate=1 \pdftrailerid{}\fi

\makeatletter
\newcommand{\citelink}[2]{\hyper@linkstart{cite}{cite.#1}#2\hyper@linkend}
\newcommand{\refentry}[1]{\leavevmode
  \Hy@raisedlink{\hyper@anchorstart{cite.#1}\hyper@anchorend}\ignorespaces}
\makeatother

\newcommand{\papertitle}{Seasonal and storage-dependent risk premia in Henry Hub natural gas futures: a latent Gaussian model approach}

\newcommand{\paperdate}{\today}
\newcommand{\paperkeywords}{natural gas futures \and risk premium \and
  seasonality \and storage \and overlapping returns \and latent Gaussian
  models \and hedging}
\newcommand{\paperjel}{C11 \and G13 \and G14 \and Q41}
\newcommand{\dataavailability}{The NYMEX Henry Hub futures prices (daily
  settlement prices of Contracts 1--4) and the storage data (weekly and
  monthly working gas in underground storage) are publicly available from
  the US Energy Information Administration; the few final settlements
  missing from EIA's daily futures file are taken from EIA's
  \emph{Natural Gas Weekly Update}. The code can be found in \texttt{https://github.com/shouryadutta/Henry-hub-risk-premia/}.}

\renewenvironment{abstract}
  {\begin{center}\large\scshape Abstract\end{center}\begin{quote}}
  {\end{quote}}

\begin{document}

\begin{center}
  \rule{\linewidth}{2pt}\par
  \vspace{0.2in}
  {\LARGE\bfseries \papertitle\par}
  \vspace{0.2in}
  \rule{\linewidth}{2pt}\par
  \vspace{0.3in}
  \begin{tabular}[t]{@{}c@{}}
    \textbf{Shourya Dutta} \orcidlink{0000-0001-6867-2530}\\
    Independent Researcher\\
    \texttt{shouryadutta7777@gmail.com}
  \end{tabular}
  \hspace{1.5em}
  \begin{tabular}[t]{@{}c@{}}
    \textbf{Arka Banerjee} \orcidlink{0009-0004-2514-5879}\\
    Indian Institute of Science Bengaluru\\
    \texttt{arkab1@iisc.ac.in}
  \end{tabular}
  \\[1.5em] 

  \begin{tabular}[t]{@{}c@{}}
    \textbf{Arpan Chakraborty} \orcidlink{0000-0002-7777-5643}\\
    Department of Economics\\
    JAIN (Deemed-to-be University), Bengaluru\\
    \texttt{arpan.ms97@gmail.com}
  \end{tabular}\par
  \vspace{0.25in}
  \paperdate\par
\end{center}

\begin{abstract}
Are Henry Hub natural gas futures biased predictors of final settlement, and
does the bias vary with delivery month and storage? We study 1{,}426
held-to-expiry returns, 1994--2024, on contracts bought one to four months
ahead, modelling their overlap through shared calendar-time shocks. On
average, futures are close to unbiased: long positions earn $-0.3\%$ to
$-1.1\%$, with intervals including zero. With about 98\% posterior
probability, winter contracts bought two to four months ahead earn less than
summer contracts, by an estimated 1.4 to 3.6 percentage points. They cost
buyers roughly \$600 to \$1{,}400 each, but the intervals include zero. The
seasonal gap varies widely between years but not detectably with shale gas or
LNG exports. High storage predicts lower premia, but only in timely weekly
data. Both effects appear only when they can grow with the holding period. In
simulations our intervals have near-nominal coverage; naive OLS intervals do
not.
\end{abstract}

{\def\and{\unskip\nobreak\ $\cdot$\ }%
\par
\noindent\textbf{\textit{JEL classification}}\enspace\paperjel\par}

\onehalfspacing

\section{Introduction}\label{sec:intro}

A gas utility that buys Henry Hub futures to hedge against increases in natural gas prices, or a producer that sells them to hedge against price declines, takes a position whose expected payoff depends on the relationship between the futures price and the price ultimately realized at delivery. If futures prices were unbiased predictors of their final settlement values, the expected price change on a long futures position would be zero. This paper investigates the expected return on Henry Hub natural gas futures positions initiated one to four months before the delivery month and held to expiry. Specifically, we examine how this return varies across delivery months and with the state of natural gas storage, whether its seasonal pattern changed across the shale-gas and LNG-export eras, what it implies for hedgers, and how sensitive the conclusions are to the treatment of dependence among futures returns. Throughout, we define the futures risk premium as the expected return on a long position held to expiry and translate results reported under the opposite sign convention.

Three features of the data complicate the estimation of these risk premia. First, natural gas futures exhibit pronounced seasonality in volatility, with volatility generally higher in winter than in summer (\citelink{suenaga2008}{Suenaga, Smith and Williams, 2008}). Because expected log returns differ from expected simple returns through a variance-dependent convexity adjustment, seasonal volatility can affect measured average log returns independently of the underlying expected simple return (Section~\ref{sec:theory}). Second, returns across holding horizons overlap: the four returns associated with a given delivery month have nested holding periods, while returns on neighbouring delivery contracts share exposure to common calendar-time price movements. Ignoring this dependence can substantially understate standard errors and overstate statistical significance; in the special case of overlapping returns constructed from independent, equally volatile increments, the standard error can be understated by a factor of approximately the square root of the holding horizon (\citelink{hansen1980}{Hansen and Hodrick, 1980}). Standard HAC and related covariance estimators provide corrections under appropriate assumptions, but their finite-sample performance and ability to capture the full dependence structure warrant examination. Third, commodity pricing theory predicts that physical inventory conditions help explain futures risk premia (\citelink{gorton2013}{Gorton, Hayashi and Rouwenhorst, 2013}). However, storage conditions are also related to past prices and returns, potentially linking the storage regressor to the historical price shocks shared by overlapping futures returns.

This paper makes two contributions. The first is a profile of the Henry Hub
premium by delivery month, horizon and storage state, estimated from realized
returns with its uncertainty and kept separate from the seasonal convexity
term. The second is a model of the premium in which the overlap between
returns enters directly, as shocks shared over calendar time, rather than
through a correction to the standard errors afterwards.

We study the realized held-to-expiry log returns of NYMEX Henry Hub futures
bought one to four months before the delivery month, on average 0.4 to 3.4
months before expiry: 1{,}426 returns on 358 delivery months, from February 1994 to April 2024. We specify a latent Gaussian model and conduct approximate Bayesian inference using integrated nested Laplace approximations (\citelink{rue2009}{Rue, Martino and Chopin, 2009}). Its
mean has a horizon effect; an effect for each delivery month and a
nonlinear storage curve, both rates per month held, which grow with
the time to expiry as a premium that accrues over the holding period does;
and a season-year effect. The dependence between
returns enters through shocks on calendar segments, the periods between
consecutive sampling dates and expiries: market shocks shared by all
contracts trading in a segment, with a higher variance in the heating
season; winter-strip shocks shared by the winter-delivery contracts among
them; and shocks specific to each contract. A return is the sum of the
shocks of the segments it spans, so each calendar episode counts once. A
stability model lets the seasonal profile evolve from one gas year to the
next, and posterior draws translate the premium to the arithmetic scale, to
dollars per contract, to the market price of risk and to optimal hedge
ratios.

Five results stand out. First, log returns are negative at every horizon,
from $-0.74\%$ at one month to $-4.6\%$ at four for an average delivery
month at normal storage, but most of this is convexity: on the arithmetic
scale the premium of an average delivery month is $-0.3\%$ to $-1.1\%$, and
no 95\% interval excludes zero. Over 1994--2024, Henry Hub futures have been
close to unbiased predictors of their final settlement on average, with, if
anything, a small premium paid by buyers. Second, the premium is seasonal.
Treated as independent, the returns show winter delivery returning about
2.0 points per month held less than summer delivery; once the overlap is
modelled the gap narrows by about 40\% but survives, at 1.2 points per
month held. The model's market shocks, more volatile in the heating season,
take up the seasonal part of the market's convexity term, and on the
arithmetic scale, which adds back the rest of it, winter contracts earn 1.4
to 3.6 points less than summer contracts at two to four months, with
intervals that exclude zero.
Third, the seasonal premium varies substantially from one gas year to the
next but has not changed detectably with shale gas or LNG exports. Fourth,
storage predicts the premium: with storage 20 points above its five-year
norm the expected log return over four months is about 1.6 points lower,
with an interval that excludes zero, and with storage 20 points below it,
about 1.75 points higher, with an interval that touches zero. The relation is predictive, not causal. A simulation
calibrated to the data shows that the model's storage bias is small and
runs the other way, but the slope disappears when storage is measured by
the monthly survey, which is about two and a half or three and a half
months old on the sampling date, so it rests on the timely weekly measure.
That measure was public only from May 2002: on the sampling dates since then
the effect of high storage holds, while that of low storage is half as
large, with an interval that includes zero. Fifth, for hedgers the premium matters little in
summer, when it costs a buyer next to nothing per contract and leaves the
optimal hedge ratio near one, and more in winter, when it costs a buyer
roughly \$600 to \$1{,}400 per contract bought two to four months ahead
and, for moderate risk aversion, moves a utility's optimal hedge ratio to
about 0.9 and a producer's to about 1.1. These are posterior medians: the
intervals of the winter costs include zero and those of the hedge ratios a
full hedge. The evidence is stronger for the gap between winter and summer:
winter contracts earn less than summer contracts with a posterior
probability of about 98\%.

The way the overlap is handled changes the estimates as well as their
uncertainty. The random-effects analogue of two-way clustering, crossed
effects for the delivery month and the sampling date, rebuilds the price
levels, which move with storage, and produces storage effects three to
seven times the model's, which simulations on the sample's own design show to be
at least partly spurious, and horizon effects up to three points more
negative.
Two-way clustered intervals for the horizon effects are up to 1.8 times too
narrow relative to the model's, while Driscoll--Kraay intervals are close to
the model's for the horizon effects but more than twice as wide for the
seasonal contrast. How the seasonal and storage effects scale with the
holding period matters as much: with one curve for all horizons, both are
pinned to the shortest, least noisy horizon; the storage effect vanishes
and the seasonal contrast reverses sign. In simulations with fat tails,
volatility that changes from year to year and a winter strip,
the model's intervals cover the horizon, seasonal and storage effects at
about the nominal rate, and its tests for seasonal and storage effects have
the right size where clustered and naive standard errors find spurious
effects. Smoothing the delivery-month profile, the usual choice, would have
shrunk the seasonal contrast by about three quarters.

\subsection{Related literature}\label{sec:literature}

The paper relates to four strands of work. The first, going back to \citelink{fama1987}{Fama
and French (1987)}, measures the bias of futures prices. For natural gas,
\citelink{movassagh2005}{Movassagh and Modjtahedi (2005)} find NYMEX futures 3 to 12 months ahead to
be biased predictors over 1990--2003, consistent with normal backwardation,
and \citelink{modjtahedi2005}{Modjtahedi and Movassagh (2005)} add a time-varying bias and a positive
linear link between storage and the basis. \citelink{chiouwei2006}{Chiou Wei and Zhu (2006)} model the convenience yield and risk premium jointly. For UK gas, \citelink{hobaekhaff2008}{Hob{\ae}k
Haff, Lindqvist and L{\o}land (2008)} and \citelink{martinez2018}{Mart\'inez and Torr\'o (2018)} find
forward and futures prices above the expected spot price, the opposite sign
to the early US results. We estimate the premium from realized
held-to-expiry returns, which need no spot series, by delivery month,
horizon and storage state, through 2024.

The second strand concerns seasonality. \citelink{martinez2018}{Mart\'inez and Torr\'o (2018)} find UK
premia larger and more volatile in winter, and \citelink{shao2015}{Shao, Bhar and Colwell (2015)}
estimate a seasonal premium for US gas inside a three-factor model of the
term structure. \citelink{hevia2018}{Hevia, Petrella and Sola (2018)} show that treating
seasonality as fixed when it drifts can misattribute seasonal swings to other risk factors. \citelink{garciamirantes2012}{Garc\'ia Mirantes, Poblaci\'on and Serna (2012)} and \citelink{chen2022}{Chen, Chiou-Wei and Zhu
(2022)} model stochastic seasonality in natural gas prices, the latter specifically in US spot prices. \citelink{ewald2022}{Ewald et al. (2022)}
find a seasonality in the month of trading rather than of delivery: Henry
Hub futures of every maturity tend to peak when traded in June and to bottom
out when traded in February. Our profile compares delivery months and
largely leaves such a common pattern out (Section~\ref{sec:model}). We do not claim to be
the first to show that gas premia are seasonal. What we add to this strand is an
uncertainty-quantified delivery-month profile of the Henry Hub
premium from realized returns, its evolution across gas years and eras, and
the separation of the seasonal premium from the seasonal convexity term.

The third strand links inventories to futures prices and returns. \citelink{gorton2013}{Gorton,
Hayashi and Rouwenhorst (2013)} find that the basis falls with inventories at
a decreasing rate and that premia fall with inventories when energy
commodities are pooled, and \citelink{considine2001}{Considine and Larson (2001)} find a risk premium
on holding oil and gas inventories that rises with volatility. For US gas,
\citelink{chen2023}{Chen, Hartley and Lan (2023)} show that temperature
measures built from hourly data help to explain weekly changes in storage
and daily changes in futures prices. We estimate a
nonlinear storage effect on the premium of one market, with posterior bands,
and find the declining inventory–premium relationship that
\citelink{gorton2013}{Gorton et al.}\ report for pooled energy commodities.

The fourth strand concerns inference with overlapping observations (\citelink{hansen1980}{Hansen
and Hodrick, 1980}; \citelink{newey1987}{Newey and West, 1987}; \citelink{driscoll1998}{Driscoll and Kraay, 1998}; \citelink{cameron2011}{Cameron,
Gelbach and Miller, 2011}; \citelink{brittenjones2011}{Britten-Jones, Neuberger and Nolte, 2011}). The first four accommodate particular forms of dependence through covariance corrections, and the last transforms the regression so that the returns in it no longer overlap; our returns share shocks along two overlapping calendar dimensions, which we model directly. \citelink{suenaga2008}{Suenaga, Smith and
Williams (2008)} treat contracts with overlapping lives as one joint structure
for their variances; we do so for the premium. Recent work in this journal
studies commodity premia across many markets, through trader positions
(\citelink{marechal2023}{Mar\'echal, 2023}) or term-structure models (\citelink{kim2025}{Kim, 2025}). This paper instead
resolves the premium of a single, strongly seasonal market by delivery
month, horizon and storage state, and asks how much of the apparent evidence
survives once the dependence in overlapping futures returns is modelled.

Section~\ref{sec:materials} sets out the theory, from the market price of
risk to the seasonal convexity term and the optimal hedge ratio
(Section~\ref{sec:theory}), the data (Section~\ref{sec:data}) and the models
(Section~\ref{sec:methods}). Section~\ref{sec:results} reports the results,
with the robustness checks in Section~\ref{sec:robustness}.
Section~\ref{sec:pricing} discusses what they imply for pricing and hedging
and compares them with earlier estimates. Section~\ref{sec:conclusion}
concludes.

\section{Data and methods}\label{sec:materials}

\subsection{Theory}\label{sec:theory}

\subsubsection{The premium and the market price of risk}

Let $F_t(d)$ be the futures price on date $t$ of the contract for delivery
month $d$, $T_d$ its last trading day and $F_{T_d}(d)$ its final
settlement. A futures position costs nothing to enter and is marked to
market, so under the risk-neutral measure $\mathbb{Q}$ the futures price is
a martingale,
\begin{equation}
  F_t(d) = \mathbb{E}^{\mathbb{Q}}\big[F_{T_d}(d) \mid \mathcal{F}_t\big],
  \qquad 0 \le t \le T_d ,
\end{equation}
whether or not interest rates are random (\citelink{shreve2004}{Shreve, 2004}, Section 5.6). A
futures return is therefore an excess return by construction, and no
interest-rate data are needed. By the martingale representation theorem,
$dF_t(d) = \sigma_t(d)\,F_t(d)\,d\widetilde{W}_t$ under $\mathbb{Q}$ for an
adapted volatility $\sigma_t(d) > 0$. Girsanov's theorem links $\mathbb{Q}$
to the physical measure $\mathbb{P}$ through the market price of risk
$\Theta_t$, with $d\widetilde{W}_t = dW_t + \Theta_t\,dt$, so that under
$\mathbb{P}$
\begin{equation}
  \frac{dF_t(d)}{F_t(d)} = \lambda_t(d)\,dt + \sigma_t(d)\,dW_t,
  \qquad \lambda_t(d) = \sigma_t(d)\,\Theta_t .
\end{equation}
The futures price drifts at its volatility times the market price of risk,
and
\begin{equation}
  \mathbb{E}^{\mathbb{P}}\big[F_{T_d}(d) \mid \mathcal{F}_t\big] - F_t(d)
  = \mathbb{E}^{\mathbb{P}}\Big[\int_t^{T_d} \lambda_u(d)\,F_u(d)\,du
    \;\Big|\; \mathcal{F}_t\Big]
\end{equation}
is the wedge between the two measures. When $\Theta > 0$ the futures price
lies below the expected final settlement, a long position earns a premium,
and futures are downward-biased predictors: normal backwardation in the
sense of \citelink{keynes1930}{Keynes (1930)} and \citelink{hicks1939}{Hicks (1939)}. Throughout the paper the premium is
the expected return of a long position held to expiry. Some studies, among
them \citelink{hobaekhaff2008}{Hob{\ae}k Haff, Lindqvist and L{\o}land (2008)} and \citelink{martinez2018}{Mart\'inez and Torr\'o
(2018)}, define it instead as the futures price minus the expected spot
price, the negative of ours; we translate their results into our
convention.

\subsubsection{Log returns and the seasonal convexity term}

Our models use the held-to-expiry log return
$r(d,k) = \log F_{T_d}(d) - \log F_t(d)$, with $t$ the sampling date $k$
months before delivery and $\tau = T_d - t$ the time to expiry. By the
It\^o--Doeblin formula, and because the It\^o integral has mean zero,
\begin{equation}
  \mathbb{E}^{\mathbb{P}}\big[r(d,k) \mid \mathcal{F}_t\big]
  = \Pi(d,k) - C(d,k),
\end{equation}
where, with expectations conditional on $\mathcal{F}_t$,
\begin{equation*}
  \Pi(d,k) = \mathbb{E}^{\mathbb{P}}\!\int_t^{T_d} \lambda_u(d)\,du,
  \qquad
  C(d,k) = \tfrac12\,\mathbb{E}^{\mathbb{P}}\!\int_t^{T_d} \sigma_u^2(d)\,du .
\end{equation*}
$\Pi$ is the cumulative premium over the holding period and $C$ a convexity
term that is present even when the premium is zero. Gas futures volatility
depends on the calendar month of delivery and rises as expiry approaches
(\citelink{suenaga2008}{Suenaga, Smith and Williams, 2008}), so $C$ is seasonal. With a
season-specific average volatility $\bar\sigma_{S(d)}$,
$C(d,k) \approx \tfrac12\,\bar\sigma^2_{S(d)}\,\tau$; with illustrative
annualized volatilities of 70\% for winter and 40\% for summer delivery, a
one-month holding period gives $C \approx 2.0\%$ in winter and $0.7\%$ in
summer, the size of the premia reported in the literature. A seasonal
pattern in mean log returns therefore mixes a seasonal premium with a
seasonal convexity term, and the two must be separated before the pattern is
read as a premium.

\subsubsection{Storage and the premium}

The theory of storage (\citelink{kaldor1939}{Kaldor, 1939}; \citelink{working1949}{Working, 1949}; \citelink{brennan1958}{Brennan, 1958}) and the
theory of normal backwardation meet in the two-period model of \citelink{gorton2013}{Gorton,
Hayashi and Rouwenhorst (2013)}, in which hedgers hold inventory and
speculators take the other side. The convenience yield is positive when
inventories are low enough for a stock-out and zero above that threshold,
where the cost of storage alone sets the basis (the spot price minus the
futures price, relative to the futures price). Both therefore fall with
inventories at a decreasing rate. The premium is constant in the stock-out
range. Above that range it falls as inventories rise if the volatility of
the spot price falls fast enough with them; in general the direction is
ambiguous. Under that condition low storage raises the premium, possibly
nonlinearly. \citelink{gorton2013}{Gorton et al.} test
this with linear inventory regressions across commodities; our storage curve
is a flexible version for one market. If low storage also raises
volatility, it raises the convexity term too, which flattens a storage curve
estimated from log returns relative to the premium itself.

\subsubsection{From log returns to prices and hedges}

If $r$ is approximately Gaussian with mean $\mu$ and variance $v$ given the
information at the sampling date, $\mathbb{E}^{\mathbb{P}}[e^r] =
\exp(\mu + v/2)$, so the premium on the arithmetic scale is
$\pi = \exp(\mu + v/2) - 1$; with deterministic volatility $v = 2C$, and
$\pi = e^{\Pi} - 1$ exactly. The main model (Section~\ref{sec:model})
supplies $\mu$ and $v$ by season and horizon, so each posterior draw gives
a draw of $\pi$. Its market shocks, which follow calendar time, take up
the seasonal part of the market's convexity drift, while the drift of its
winter-strip shocks, which fall on winter delivery only, and of its
contract shocks stays in its seasonal profile; so each delivery month's $\pi$ adds its own
convexity term, with the market part of an average month at its horizon
(Section~\ref{sec:pricing}). With $\sigma$ and
$\Theta$ roughly constant over the holding period, $\Pi = \bar\sigma\,
\Theta\,\tau$, which gives the market price of risk
\begin{equation}
  \Theta = \frac{\mu + \tfrac12\,\bar\sigma^2\tau}{\bar\sigma\,\tau},
\end{equation}
the drift of the futures price per month divided by its volatility per
square-root month: the quantity \citelink{kolos2008}{Kolos and Ronn (2008)} estimate for energy
commodities.

The premium also shapes hedging. Consider a utility that must buy one unit
of gas at Henry Hub at delivery and hedges by buying $h$ futures at $F_t$,
held to expiry, so that the futures converge to the delivery price and
there is no basis risk. Its cost is $K = S_T - h\,(S_T - F_t)$, where $S_T$
is the delivery price. Writing $D = \mathbb{E}[S_T] - F_t$ for the dollar
premium to a long position, a mean--variance hedger that minimizes
$\mathbb{E}[K] + \tfrac{\gamma}{2}\operatorname{Var}(K)$ chooses
\begin{equation}
  h^*_{\text{utility}} = 1 + \frac{D}{\gamma\,\operatorname{Var}(S_T)},
  \qquad
  h^*_{\text{producer}} = 1 - \frac{D}{\gamma\,\operatorname{Var}(S_T)},
\end{equation}
where the producer, which sells gas at delivery and sells $h$ futures, faces
the mirror-image problem. Dividing by $F_t$ writes both in return units,
$h^* = 1 \pm \pi/(\gamma\sigma^2)$, with $\sigma^2$ the variance of the
arithmetic return to expiry and $\gamma$ the risk aversion per unit of
notional. With a positive premium the utility hedges more than fully and
the producer less; with a negative premium the reverse. A futures bias that
can be forecast moves hedgers with low or moderate risk aversion away from
the minimum-variance hedge, while the most risk-averse hedge fully (\citelink{furio2020}{Furi\'o
and Torr\'o, 2020}); Section~\ref{sec:pricing} reports the posterior of
$h^*$. The realized gain of a marked-to-market position differs from
$F_{T_d}(d) - F_t(d)$ by the interest earned on margin flows, which over one
to four months is negligible.

\subsection{Data}\label{sec:data}

\subsubsection{Futures prices and returns}

Futures prices are the daily settlement prices of the first four NYMEX
Henry Hub natural gas contracts, as published by the US Energy Information
Administration (EIA), from 20 December 1993 to 5 April 2024. The series
stops there: EIA's table notes that futures prices after 5 April 2024 are
not available, so April 2024 is the last delivery month whose final
settlement it contains. Extending the sample would need another source of
settlement prices; we keep EIA's file, which anyone can download, so that
the analysis can be replicated from public data. The split of the sample
at January 2016 (Section~\ref{sec:stability}) shows how far the seasonal
contrast rests on the most recent years: it is $-0.92$ points per month held
before 2016 and $-2.20$ from 2016, against $-1.23$ in the full
sample, and the difference between the periods is within its uncertainty.
EIA's
Contract~1 is the contract with the earliest delivery month still trading,
and Contracts~2--4 are the next three. A contract expires three business
days before the first calendar day of its delivery month (six and five
business days for contracts up to May 1997), and its price on that day is
the final settlement. We apply this rule to the trading days in EIA's file,
after dropping the rows in which EIA fills an exchange holiday with the
previous day's prices, and check the final settlements against EIA's
\emph{Natural Gas Weekly Update}, which is available from June 2001 and
gives those of 233 of the 358 delivery months. For six of them
(December 2003, June and August 2004, January 2009, August 2012 and
December 2021) EIA's daily file is blank, misdated or wrong on the expiry
day, and the final settlement comes from the weekly update; for the other
227 the two agree. The remaining 125, which include every delivery before
June 2001, could not be checked in this way.

We sample once a month, on the first trading day on or after the 15th. On
the sampling date in month $d-k$, Contract~$k$ refers to delivery month $d$,
so each delivery month has up to four entry points, $k = 1, \dots, 4$. The
response is the held-to-expiry log return
\begin{equation}
  r(d,k) = \log F_{\text{final}}(d) - \log F_t(d)
\end{equation}
of a long position bought on the sampling date $t$ and held to final
settlement. It is not the return of a rolled front-month position, which can
differ (\citelink{martinez2018}{Mart\'inez and Torr\'o, 2018}). Because expiry falls near the end of
month $d-1$, a return sampled mid-month runs for about $k - \tfrac12$
months. We record its exact time to expiry $\tau$ as the number of trading
days divided by 21: on average 0.38, 1.37, 2.37 and 3.36 months at the four
horizons. The tables and text name the horizons by $k$, from ``1 month''
to ``4 months''; the holding period is $\tau$, which is what enters the
convexity term and the market price of risk (Section~\ref{sec:theory}). EIA's file skips a few days on which NYMEX traded, so $\tau$ is up
to four trading days short for 76 returns.

\begin{figure}[p]
  \centering
  \includegraphics[width=\textwidth]{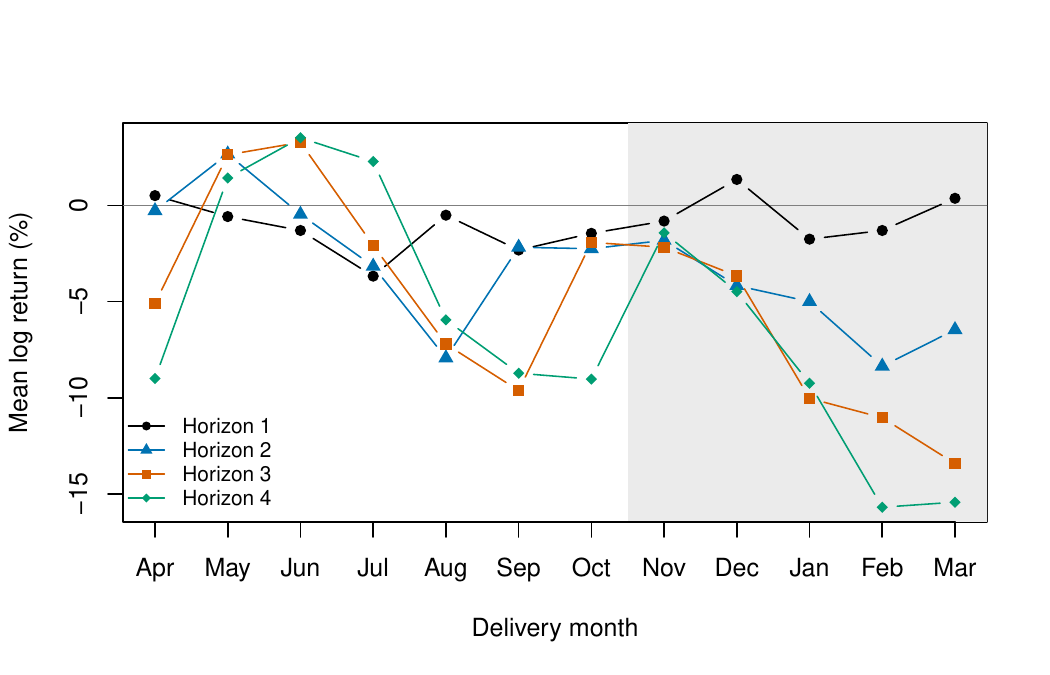}
  \caption{Mean realized log return of a long position held to expiry, by delivery month (in gas-year order, April to March) and horizon, in percent, for deliveries from February 1994 to April 2024. Each point averages 28 to 31 returns. Winter delivery months (November--March) are shaded.}
  \label{fig:returns}
\end{figure}

The sample has 1{,}426 returns on 358 delivery months, February 1994 to
April 2024, from 363 sampling dates: 358, 357, 356 and 355 returns at
horizons one to four. Five delivery months in that span are left out (May
1997, April and December 1998, April 2000 and December 2002), because EIA's
daily file has no price for the expiring contract on its expiry day and no
weekly update gives its final settlement. The mean returns at the four
horizons are $-1.0\%$, $-3.3\%$, $-5.1\%$ and $-6.0\%$, and their standard
deviations 10.5\%, 18.8\%, 23.2\% and 26.9\%
(Table~\ref{tab:descriptives}). By delivery month the means are irregular
(Figure~\ref{fig:returns}): at three and four months, late-winter deliveries
lose 9\% to 16\% on average and early-summer deliveries gain 1\% to 3.5\%,
each mean resting on about 30 returns. Twenty-nine delivery months have a return
beyond $\pm 50\%$, concentrated in 1996--97, 2000--01, 2005--06, 2008, late
2021 and 2022, and the price collapse of early 2023; the other two are March
2003 and March 2024. They stay in the main
analysis; a robustness check drops them (Table~\ref{tab:robustness}).

\subsubsection{Storage}

Our storage variable is working gas in underground storage in the Lower 48
states from EIA's weekly estimates, released on Thursdays for the week
ending the previous Friday. EIA publishes the history in two files, which
we splice and check against each other where they overlap (2010--2015). On
each sampling date we use the latest week ending at least six days before
it, so that its report was already out, and measure storage as its
deviation from the five-year average for the same day of the year,
$s_t = 100\,(S - A)/A$, the comparison EIA reports each week. The first of
these weekly reports, however, came out on 9 May 2002. EIA published the
earlier figures of its history afterwards; those up to February 2002 are
estimates made from its monthly survey and the American Gas Association's
weekly survey. On the first 100 sampling dates, January 1994 to April 2002,
a buyer therefore knew the Association's weekly figures but not the ones we
use. The weekly values are interpolated to daily values, as EIA does for its
own comparisons. Before 1999, when the five-year window reaches back before the
weekly history, the average comes from EIA's monthly series of end-of-month
stocks interpolated with a cubic spline; a straight line would cut the
corner at the spring low and create a seasonal error of about four points
in April. The storage deviation ranges from $-55\%$ to $+63\%$, with a
standard deviation of 18 points across sampling dates. A robustness check
replaces it with the monthly survey series at the lag at which it was
published, and another fit uses only the sampling dates from May 2002, when
the weekly figures were public.

\subsubsection{Calendar segments, seasons and eras}

The models capture the overlap between returns through calendar segments.
We cut the time line at every sampling date and every expiry in the sample.
A return then spans the segments from its sampling date to its expiry, and
their lengths, in trading days divided by 21, add up to its $\tau$. The
sample has 737 segments, ten trading days long on average.

The gas year runs from April to March and is labelled by its starting
year, so that a winter never splits across two gas years. Winter delivery
is November to March and summer delivery April to October; a season-year is
one season of one gas year. The eras are pre-shale (deliveries up to 2008),
shale (2009--2015) and LNG export (from 2016; the first US Gulf Coast LNG
export cargo left in February 2016).

\subsection{Models}\label{sec:methods}

\subsubsection{The baseline and the overlap between returns}

The baseline, M0, regresses the log returns by ordinary least squares on
horizon dummies and on delivery-month dummies and the storage deviation,
both multiplied by the time to expiry, so that the seasonal and storage
effects are rates per month held, as in the models below
(Table~\ref{tab:baseline}):
\begin{equation}
  r(d,k) = \beta_k + \tau_{d,k}\big(\alpha_{m(d)} + \delta\, s_t\big)
  + u_{d,k}, \qquad \sum_{m=1}^{12} \alpha_m = 0,
\end{equation}
where $\tau_{d,k}$ is the return's time to expiry in months, $m(d)$ the
calendar month of delivery, $s_t$ the storage deviation on the sampling
date $t$ and $u_{d,k}$ the forecast error. The horizon effect $\beta_k$ is
the expected log return at horizon $k$ for an average delivery month with
storage at its five-year average; $\alpha_m$ is month $m$'s deviation from
that average per month held, December's being minus the sum of the other
eleven; and $\delta$ is the change in the log return per point of storage
deviation and month held. The sample stacks, for each delivery month,
held-to-expiry returns at four horizons sampled once a month, so the
observations overlap in two ways. Returns on the same contract are nested:
$r(d,k)$ contains every price change in $r(d,k-1)$. Returns on adjacent
contracts at the same horizon span common calendar time, over which
neighbouring Henry Hub contracts move almost together. Under the null of a
constant premium, price changes over non-overlapping intervals are serially
uncorrelated, but a sum of $k$ consecutive monthly changes follows a moving
average of order $k-1$ (\citelink{hansen1980}{Hansen and Hodrick, 1980}). OLS remains consistent,
because the forecast errors still have mean zero given the information at
the sampling date, but its conventional standard errors treat the errors as
independent and so omit these positive covariances. For a single horizon
sampled monthly, the variance of the sample mean is then roughly $k$ times
its naive estimate, so naive $t$-statistics are inflated by a factor of
about $\sqrt{k}$, close to two at four months, and stacking the four
horizons adds observations but little independent information.

We therefore report, besides naive standard errors, \citelink{driscoll1998}{Driscoll and Kraay
(1998)} standard errors, which apply the \citelink{newey1987}{Newey and West (1987)} correction
with four lags to the cross-sectional averages of the scores, and two-way
clustered standard errors by delivery month and sampling date (\citelink{cameron2011}{Cameron,
Gelbach and Miller, 2011}). Clustering ignores the covariance between
different contracts sampled on different dates that share calendar time,
and kernel corrections can remain too small in finite samples when the
overlap is long (\citelink{brittenjones2011}{Britten-Jones, Neuberger and Nolte, 2011}). The latent
Gaussian models below represent these dependencies directly, and
Figure~\ref{fig:inference} compares the resulting intervals.

\subsubsection{Horizon effects and the seasonal profile}

We build the model in steps, each adding one component, and fit every step
as a latent Gaussian model by integrated nested Laplace approximations
(INLA; \citelink{rue2009}{Rue, Martino and Chopin, 2009}) with the R-INLA package. INLA computes
the posterior marginal of every parameter without simulation; with a
Gaussian likelihood, as here, its only approximation is the numerical
integration over the few hyperparameters. We report posterior means with
95\% credible intervals, the 2.5\% and 97.5\% quantiles of the marginal
posteriors. All models are fitted to log returns;
Section~\ref{sec:pricing} converts the premium to the arithmetic scale.

The first model, M1, has one mean log return per horizon:
\begin{equation}
  r(d,k) = \beta_k + \varepsilon_{d,k}, \qquad
  \varepsilon_{d,k} \sim \mathcal{N}(0, \sigma^2),
\end{equation}
where $r(d,k)$ is the log return of a long position in the contract for
delivery month $d$, bought in month $d-k$ and held to final settlement. The
horizon effects have vague normal priors (mean 0, variance 1{,}000), so M1
is the Bayesian counterpart of the horizon means in
Table~\ref{tab:descriptives}. It serves as a check of the estimation: its
posterior means equal those sample means to within $10^{-6}$ percentage
points, and its posterior standard deviations exceed the OLS standard errors
by 0.02\%.

M2 adds a seasonal profile over the calendar month of delivery, $m(d)$:
\begin{equation}
  r(d,k) = \beta_k + \tau_{d,k}\, f_{\text{season}}\big(m(d)\big)
  + \varepsilon_{d,k},
\end{equation}
where $\tau_{d,k}$ is the return's time to expiry in months. The profile is
a premium per month held: the position earns it for every month it is held,
as the cumulative premium $\Pi$ of Section~\ref{sec:theory} accrues over the
holding period. The twelve values $f_{\text{season}}(m)$ are free apart
from summing to zero, each with a diffuse normal prior (standard deviation
100 in log units), so $\beta_k$ is the expected log return at horizon $k$
for an average delivery month and $f_{\text{season}}(m)$ is month $m$'s
deviation from it per month held, as for the month effects of M0.

We do not smooth the profile. A cyclic second-order random walk over the
twelve months (\citelink{rue2005}{Rue and Held, 2005}), with a penalized-complexity
prior on its standard deviation (\citelink{simpson2017}{Simpson et al., 2017};
\citelink{sorbye2014}{S{\o}rbye and Rue, 2014}), is the usual choice for a smooth
seasonal profile, but in simulations on the sample's own design it shrinks
the winter-minus-summer contrast toward zero by about three quarters,
while the free month effects recover it with little bias
(Appendix~\ref{app:robustness}, Check~7). The residual standard deviation
$\sigma$ has a PC prior, an exponential prior that shrinks toward zero,
with $P(\sigma > 0.5) = 0.01$: 1\% prior probability for a standard
deviation above 50 percentage points of log return, so the prior is weakly
informative; halving or doubling its scale leaves the estimates unchanged
to the precision reported.

M1 and M2 treat the 1{,}426 returns as independent, with a common variance.
Their credible intervals therefore share the weakness of the naive standard
errors in Table~\ref{tab:baseline}: returns for the same delivery month, the
same sampling date or the same season are correlated, and the variance of a
return grows with its time to expiry. The main model
(Section~\ref{sec:model}) adds these features.

\subsubsection{The main model}\label{sec:model}

The main model, M3, adds to M2 a storage curve, a season-year effect and
the dependence between returns:
\begin{equation}
  \begin{split}
  r(d,k) = \beta_k &+ \tau_{d,k}\Big[f_{\text{season}}\big(m(d)\big)
  + f_{\text{storage}}(s_t)\Big] + a_{y(d),S(d)}\\
  &+ \sum_{j \in J(d,k)} \sqrt{\ell_j}\,\big(e_j + \mathds{1}_{\mathrm{W}}(d)\,w_j
  + c_{d,j}\big) + \varepsilon_{d,k}.
  \end{split}
\end{equation}
The storage curve $f_{\text{storage}}$ is a second-order random walk over
the storage deviation, grouped into 20 equal-width bins (one of them
empty); it is fixed at zero
for normal storage, so that $\beta_k$ remains the expected log return at
horizon $k$ for an average delivery month at normal storage. Like the
seasonal profile, it is a rate per month held, multiplied by the time to
expiry: a premium that depends on the delivery month or on storage accrues
over the holding period, as $\Pi$ does in Section~\ref{sec:theory}. The
season-year effect $a_{y,S}$ is an independent Gaussian effect shared by the
delivery months of season $S$ of gas year $y$ (Section~\ref{sec:stochastic}).
The overlap enters through the calendar segments of Section~\ref{sec:data}:
$J(d,k)$ is the set of segments from the sampling date to the expiry of
$d$, $\ell_j$ is the length of segment $j$ in months, the market shock $e_j$
is shared by all contracts trading over segment $j$, the winter-strip shock
$w_j$ by the winter-delivery contracts among them
(the indicator $\mathds{1}_{\mathrm{W}}(d)$ is one if $d$ is a winter
delivery month, November to March, and zero otherwise), and the contract shock $c_{d,j}$ belongs to the contract for
delivery month $d$; $\varepsilon_{d,k}$ is settlement noise. The market and
winter-strip shocks each have one variance for segments in the heating
season, November to March, and another for the rest of the year; the
contract shocks have one variance for winter and another for summer
delivery. Given the mean terms, the variance of a return is
\begin{equation}
  \begin{split}
  \operatorname{Var}\big(r(d,k)\big) = \sigma_a^2
  &+ \sigma^2_{e,\mathrm{W}}\,\tau^{\mathrm{W}}
  + \sigma^2_{e,\mathrm{S}}\,\big(\tau - \tau^{\mathrm{W}}\big)
  + \mathds{1}_{\mathrm{W}}(d)\big[\sigma^2_{w,\mathrm{W}}\,\tau^{\mathrm{W}}
  + \sigma^2_{w,\mathrm{S}}\,\big(\tau - \tau^{\mathrm{W}}\big)\big]\\
  &+ \sigma^2_{c,S(d)}\,\tau + \sigma_\varepsilon^2 ,
  \end{split}
\end{equation}
where $\tau^{\mathrm{W}}$ is the part of the time to expiry that falls in
November--March. The variance grows with the time to expiry and is larger in winter.
A single market variance fits almost as well, lowering the log marginal
likelihood by only 0.6: the winter-strip shocks of the heating season then
take up more of its extra variance. The winter-strip shocks let the winter contracts move
together against the summer ones, as the winter strip of the futures curve
does when news about the weather or storage arrives in the heating season.
Without them, M3 treats those joint moves as independent contract shocks,
its leave-one-out predictions of winter returns are too wide, and its log
marginal likelihood is lower by 100.1; with them, the comparison
between winter and summer delivery, which those moves disturb, is less
precise (Section~\ref{sec:results_main}). The four horizons of a delivery
month share the shocks of the segments they have in common, and different
contracts share the market shocks, and winter contracts the winter-strip
shocks, of the calendar time they overlap.

A segment shock is news that arrives after the sampling dates of the
returns that load on it, so it is uncorrelated with their storage
deviations. Storage on later dates does respond to it, however, and in
simulations in which storage tracks past prices much more closely than in
the data, M3's storage curve tilts by about one point per month held. With
storage calibrated to the data, its bias is under a quarter of a point, and
in both cases it runs against the slope found in the data
(Table~\ref{tab:robustness}, Check~5). In simulations with fat tails,
volatility that changes from year to year and a winter strip, M3's
intervals cover the horizon, seasonal and storage effects at about the
nominal rate, while M3 without the winter-strip shocks covers the seasonal
contrast in only 79\% of them (Table~\ref{tab:coverage}, Check~7).
In such simulations without a premium, the market shocks take up the
seasonal part of the market's convexity term, while the convexity term of
the winter-strip shocks, which fall on winter delivery only, and of the
contract shocks stays in the seasonal profile (Appendix~\ref{app:robustness}, Check~7);
Section~\ref{sec:pricing} converts the premium to the arithmetic scale
accordingly. The market shocks would likewise take up any other seasonal
drift common to all contracts, a tendency of the whole futures curve to rise
at one time of the year and fall at another. M3's seasonal profile therefore
compares delivery months over the calendar time that their contracts share,
and largely leaves such a drift out. Every standard
deviation has a PC prior with $P(\sigma > 0.5) = 0.01$, as in M2. The model
is fitted through R-INLA's stack interface, with the optimizer tolerance
tightened to $10^{-6}$, because at the default it can stop at one of two
nearby points.

\subsubsection{Stochastic seasonality}\label{sec:stochastic}

Under market efficiency, news-driven returns over disjoint periods are
uncorrelated, and the calendar segments of the main model
(Section~\ref{sec:model}), with their market and winter-strip shocks,
already account for the price moves that overlapping returns share. Any remaining correlation between the returns on,
say, the December and February contracts of the same winter must therefore
come from a shared expected return: a seasonal premium that varies from year
to year, or stochastic seasonality in the sense of \citelink{hevia2018}{Hevia, Petrella and Sola
(2018)}. M3 allows for it with the season-year effect
$a_{y,S} \sim \mathcal{N}(0, \sigma_a^2)$, independent across the 62
season-years of the sample and shared by the delivery months of season $S$
(winter, November--March, or summer, April--October) of gas year $y$, which
runs from April to March so that a winter is never split. Its standard
deviation $\sigma_a$ has a PC prior like the other standard deviations.
Without it, the winter-versus-summer contrast would be estimated as if it
rested on the number of delivery months in each season rather than on the
number of winters and summers.

To ask whether the seasonal profile itself has changed, the stability model
M3b replaces the fixed profile and the season-year effect by one profile per
gas year:
\begin{equation}
  r(d,k) = \beta_k + \tau_{d,k}\Big[f_{y(d)}\big(m(d)\big)
  + f_{\text{storage}}(s_t)\Big]
  + \sum_{j \in J(d,k)} \sqrt{\ell_j}\,\big(e_j + \mathds{1}_{\mathrm{W}}(d)\,w_j
  + c_{d,j}\big) + \varepsilon_{d,k},
\end{equation}
where $y(d)$ is the gas year of delivery month $d$, one of the 32 from 1993
to 2024. The horizon effects, the storage curve, the market, winter-strip
and contract shocks and the settlement noise are those of M3, with the same
priors. Unlike the
free month effects of M2 and M3, each profile
$f_y = \big(f_y(1), \dots, f_y(12)\big)$ is smoothed: a cyclic second-order
random walk over the twelve delivery months (\citelink{rue2005}{Rue and Held, 2005}), per
month held, with density
\begin{equation}
  p(f_y \mid \sigma_f) \propto \exp\bigg\{-\frac{c}{2\sigma_f^2}
  \sum_{m=1}^{12} \big[f_y(m-1) - 2 f_y(m) + f_y(m+1)\big]^2\bigg\},
  \qquad \sum_{m=1}^{12} f_y(m) = 0,
\end{equation}
where $f_y(0) = f_y(12)$ and $f_y(13) = f_y(1)$, so that December and
January are neighbours, and the constant $c$ scales the random walk so that
each $f_y(m)$ has prior variance $\sigma_f^2$
(\citelink{sorbye2014}{S{\o}rbye and Rue, 2014}). Consecutive years are linked by a
first-order autoregression, $f_y = \rho f_{y-1} + \sqrt{1-\rho^2}\,\omega_y$,
where $f_1$ and the innovations $\omega_y$ are independent, each with the
density above. Every profile then has that density, with prior mean zero,
and
\begin{equation}
  \operatorname{Cov}\big(f_y(m), f_{y'}(m')\big)
  = \sigma_f^2\,\rho^{|y-y'|}\,\Sigma_{mm'},
\end{equation}
where $\Sigma$ is the correlation matrix of the scaled random walk under the
sum-to-zero constraint. With $\rho = 1$ every year has the same smoothed
profile, and M3b reduces to M3 without the season-year effect and with that
smoothed profile in place of the free month effects; with $\rho = 0$ the
profiles are independent from year to year. The standard deviation
$\sigma_f$ has a PC prior with $P(\sigma_f > 0.5) = 0.01$, like the other
standard deviations. The PC prior for $\rho$
(\citelink{sorbye2017}{S{\o}rbye and Rue, 2017}) takes $\rho = 1$ as its base model, so it shrinks
toward a fixed profile and the data must move the model away from it; we
set $P(\rho > 0.7) = 0.7$.

We summarize M3b by era. For each of 4{,}000 draws from the joint posterior
we average the year-specific values of each calendar month over the delivery
months of the pre-shale (deliveries up to 2008), shale (2009--2015) and
LNG-export (from 2016) eras, and report the posterior mean and the 2.5\% and
97.5\% quantiles of these averages (Figure~\ref{fig:eras}), each era's
winter-minus-summer contrast, and the differences between eras. A single
year's value is weakly identified, because a delivery month's premium is
hard to tell apart from the market move in the last segment before its
expiry, which all four of its returns share; averaging over the years of an
era reduces this.

\subsubsection{Alternatives and inference}

A natural alternative to the segment shocks is the random-effects analogue
of two-way clustering: crossed independent effects for the delivery month
and the sampling date, with the residual variance proportional to $\tau$
(M3c):
\begin{equation}
  r(d,k) = \beta_k + \tau_{d,k}\Big[f_{\text{season}}\big(m(d)\big)
  + f_{\text{storage}}(s_t)\Big] + \eta_d + \zeta_t + \varepsilon_{d,k},
  \qquad \varepsilon_{d,k} \sim \mathcal{N}\big(0, \sigma^2\tau_{d,k}\big),
\end{equation}
where the delivery-month effect $\eta_d \sim \mathcal{N}(0, \sigma_\eta^2)$
is shared by the returns on delivery month $d$, the sampling-date effect
$\zeta_t \sim \mathcal{N}(0, \sigma_\zeta^2)$ by the returns sampled on
date $t$, and all these terms are independent; $\sigma_\eta$,
$\sigma_\zeta$ and $\sigma$ have the PC prior of M3. Given the mean terms,
two returns are therefore correlated only if they share a delivery month or
a sampling date. It fails, and we keep it to show why. Returns are differences of log
prices, so these effects rebuild the price levels, which are persistent and
move with storage. The effects are then correlated with the covariates, and
the estimates absorb that correlation (\citelink{mundlak1978}{Mundlak, 1978}; \citelink{hodges2010}{Hodges and Reich,
2010}). On simulated returns with no storage effect, M3c finds storage
effects of about $+3.4$ and $-3.9$ points per month held (Table~\ref{tab:robustness}, Check~5). M3c
has the same mean terms as M3 without the season-year effect, against which
Figure~\ref{fig:inference} compares it.

We compare models with the same overlap structure by the widely applicable
information criterion (WAIC) and the log pseudo-marginal likelihood (LPML),
and across structures by the log marginal likelihood (Table~\ref{tab:m3}). The
log marginal likelihood also depends on the prior of the twelve month
effects, which is diffuse by design, so it cannot judge the seasonal profile
itself; for that we rely on WAIC and LPML.
Leave-one-out criteria partly measure how well a left-out return is
predicted from the returns it overlaps with, and they vary by up to about 9
and 2 points between identical refits, while the log marginal likelihood
varies by less than 0.1. Derived quantities, such as the premium on the
arithmetic scale and the hedge ratios of Section~\ref{sec:pricing}, come
from 20{,}000 joint posterior draws of M3's effects and variances.

\section{Results}\label{sec:results}

\subsection{The baseline}\label{sec:baseline}

Table~\ref{tab:baseline} reports the baseline model M0, an OLS regression of
the held-to-expiry log return on horizon effects and on delivery-month
effects and the storage deviation, both per month held. For an average
delivery month with normal storage, the mean log return of a long position
is negative at every horizon and grows with it, from $-1.00\%$ at one month
to $-6.13\%$ at four. More than half of each figure is convexity rather than
premium: a mean log return lies below the mean arithmetic return by roughly
half the return variance, 0.6~points at one month and 3.6 at four
(Table~\ref{tab:descriptives}). Section~\ref{sec:pricing} estimates the
premium on the arithmetic scale. Per month held, month effects are lowest
for late-winter delivery (February $-2.88\%$, March $-3.08\%$) and highest
for early summer (May $+2.78\%$, June $+2.98\%$). On average, winter
delivery returns 1.95~points per month held less than summer delivery; 0.2
to 0.8 of these points, depending on the horizon, reflect the higher
volatility of winter returns. In M0 storage has no detectable effect: a level
10~points above the five-year average goes with a return 0.19~points per
month held higher ($|t| < 1.4$ under all three standard errors).

Naive OLS treats the 1,426 returns as independent with a common variance,
giving every horizon effect the same standard error although volatility rises
from 10.5\% at one month to 26.9\% at four. Driscoll--Kraay standard errors,
which allow correlation among returns on the same and nearby sampling dates,
are 0.59 times the naive ones at one month, 2.3 times at four, and 2.2 to
2.3 times for storage and the winter-minus-summer contrast. The seasonal
evidence weakens most: the month effects are jointly significant under naive
standard errors ($p < 0.001$), less so under Driscoll--Kraay ($p = 0.038$)
and not under two-way clustering ($p = 0.185$), and the $t$-statistic of the
winter-minus-summer contrast falls from $-3.86$ to $-1.75$ and $-1.90$. The
horizon effects at two to four months stay significant under Driscoll--Kraay
($|t|$ of 2.5 to 2.7) and differ from one another ($p = 0.039$), but
convexity also grows with the horizon. Two-way clustering gives smaller
horizon standard errors than Driscoll--Kraay (1.43 against 2.47 at four
months), consistent with its ignoring the overlap between neighbouring
delivery months sampled on different dates, which share neither cluster; its
covariance matrix is also not positive semi-definite in directions that
compare horizons. The main model (Section~\ref{sec:model}) therefore
represents these dependencies directly.

\subsection{The main model}\label{sec:results_main}

The four specifications of Table~\ref{tab:m3}, Panel~A, share M3's
overlap structure and add its mean terms one at a time. By WAIC and LPML
the seasonal profile improves the fit, by 116 and 16 points, and the storage
curve by a further 13 and 5, more than these criteria move between
identical refits (up to about 9 and 2). The season-year effect worsens it,
by 34 and 6 points. The log marginal likelihood falls by 110.0 with the
seasonal profile and by a further 32.4 with the storage curve, and rises by
5.7 with the season-year effect. It charges each term for the volume of its
prior, and the twelve month effects have a deliberately diffuse one, a
standard deviation of 100 log points per month held. Narrowing it to 1 or
0.1, still far wider than any month effect, raises the log marginal
likelihood by 50.7 and 75.9, about eleven times the log of the ratio of scales,
and moves neither WAIC, LPML nor the seasonal contrast; but even at 0.1 the
log marginal likelihood falls short of the model without the profile, by
34. A single winter-minus-summer rate in place of the twelve effects fares
no better: it comes out at $-0.32$ points per month held ($-1.07$ to
0.43), and neither the log marginal likelihood nor WAIC and LPML favour it.
Such a rate is in effect the difference between November and October
delivery, contracts that trade together outside the heating season, when
the winter-strip shocks are small; the step from March to April delivery,
which carries most of the profile's contrast, is measured in the heating
season, when they are large. The evidence for the seasonal premium is
therefore the posterior of the profile and WAIC, not the marginal
likelihood. We keep all three terms in M3: the paper's questions concern
them, and their posteriors, rather than a choice between models, show how
large they can be. That the seasonal and storage curves are rates per month
held is better supported: against one curve for all horizons, the rates
improve WAIC by 113 and LPML by 19. The log marginal likelihood favours the single curve by 14, about what
the prior alone gives it: the same prior is wider, relative to the
posterior, for an effect per month held than for one per return, which
costs the rates about 16 (Table~\ref{tab:horizon}).

\paragraph{The level of the premium.}
M3 gives horizon effects of $-0.74\%$, $-2.60\%$, $-3.85\%$ and $-4.55\%$
for an average delivery month at normal storage (Table~\ref{tab:m3},
Panel~B). Their 95\% intervals exclude zero at two months and, only just, at
three. They are less negative than the OLS estimates of
Table~\ref{tab:baseline}, by 0.3 points at one month and 0.8 to 1.6 points
at two to four months, because M3 counts each calendar episode once instead
of up to four times and gives the more volatile heating-season periods less
weight. M3's intervals are about as wide as the Driscoll--Kraay intervals
(0.92 to 1.06 times) and 1.1 to 1.8 times as wide as the two-way clustered
ones (Figure~\ref{fig:inference}), so clustering understates the uncertainty
at long horizons. Most of each horizon effect is convexity rather than
premium (Section~\ref{sec:theory}); on the arithmetic scale the interval of the premium of
an average delivery month excludes zero at no horizon
(Section~\ref{sec:pricing}).

\paragraph{Seasonality.}
Treating returns as independent produces a strong seasonal pattern. In M2,
per month held, the months from January to March return $-1.5\%$ to
$-3.1\%$ and May to July $+1.8\%$ to $+3.0\%$ relative to the average month
(Figure~\ref{fig:seasonal}, grey), and the bands of five months (not drawn)
exclude zero;
in M0 winter delivery returns 1.95 points per month held less than summer
delivery, significantly so under naive standard errors. Once the overlap is
modelled, the pattern shrinks and partly changes shape: late winter is still
lowest, but April becomes the highest month, and November and December fall
below the average. M3's profile runs from
$-0.83$ points per month held in March to $+1.12$ in April; the bands of
five months, April to July and November, exclude zero, and the
winter-minus-summer contrast is $-1.23$ points per month held (95\%:
$-2.21$ to $-0.23$), about 62\% of M2's $-1.98$. At the horizons' average
times to expiry it is $-0.5$, $-1.7$, $-2.9$ and $-4.1$ points
(Table~\ref{tab:horizon}). The independent models count each large
calendar episode up to four times, through the overlapping horizons of
neighbouring delivery months, so a few episodes weigh heavily on the
delivery-month means. This makes their estimates less precise rather than
inconsistent: in simulations the bias of the OLS contrast is only $-0.17$
points per month held (Appendix~\ref{app:robustness}, Check~7). In M3 these
episodes are market shocks, and the joint moves of the winter contracts
against the summer ones are winter-strip shocks. Those
moves disturb the comparison between winter and summer delivery itself, so
modelling them widens the interval of the contrast by about half, against
M3 without them. Even so, the interval is about half as wide as the
Driscoll--Kraay and clustered ones, and in simulations with fat tails,
changing volatility and a winter strip it covers the true contrast in
97\% of cases, against 79\% for M3 without the winter-strip
shocks (Table~\ref{tab:coverage}).

The rate per month held matters here. With one profile for all horizons,
winter delivery comes out above summer, by $+2.6$ points ($0.4$ to $4.8$): that profile is close to the
effects at one month, whose returns are the least noisy, and imposes them on
the longer horizons, where the deficit of winter delivery is largest.
Estimated separately for each horizon, the profiles are noisy, with winter
minus summer $+1.4$ points at one month and $-2.5$ to $-4.7$ at two to four,
every interval including zero, and that form fits worse than the rates, by
29 in WAIC and 19 in LPML (Table~\ref{tab:horizon}).

The season-year effect has a standard deviation of 3.1\% (95\%: 2.1 to
4.3). It barely changes the profile (January $-0.68$ against $-0.63$ points
per month held without it) or its bands, which are as wide as without it.
It widens the interval of the one-month horizon effect by 28\% and changes
those of the other effects by 3\% or less. Section~\ref{sec:stability}
asks whether the profile itself has changed over time.

\paragraph{Storage.}
The storage curve slopes down (Figure~\ref{fig:storage}). Per month held,
twenty points below normal storage it is $+0.52$ points (95\%: $-0.00$ to
1.11) and twenty points above, $-0.49$ ($-0.94$ to $-0.04$); it rises to
about $+0.9$ at 40 to 46 points below normal and falls to $-1.6$ at 61
above, with bands that exclude zero at 33 to 40 and 10 to 16 points below
normal, and from 19 to 61 points above.
Over four months, storage 20 points above normal lowers the
expected log return by 1.6 points, with an interval that excludes zero,
and storage 20 points below raises it by 1.75, with an interval that
touches zero
(Table~\ref{tab:horizon}). M0's linear effect is small and of the other
sign, $-0.38$ and $+0.36$ points per month held at the same levels, with
intervals that include zero. The slope is the pattern
\citelink{gorton2013}{Gorton, Hayashi and Rouwenhorst (2013)} find for
pooled energy commodities: premia that fall as inventories rise. Like
theirs, it is a predictive relation rather than a causal one: the curve
describes the premium a buyer can expect given storage, but storage and the
premium may both respond to the same news. EIA's weekly figures were public
only from May 2002 (Section~\ref{sec:data}). On the sampling dates since
then the effect above normal storage is close to the full sample's, $-0.41$
($-0.80$ to $-0.03$), but the one below is half as large, $+0.26$ ($-0.28$
to 0.76). The slope survives without February 2021 and the deliveries of
2022; without the 29 delivery months that have a return beyond $\pm 50\%$ it
is weaker below normal storage, where its interval includes zero; and it
disappears when storage is measured by EIA's monthly survey, which is about
two and a half or three and a half months old at the sampling date
(Table~\ref{tab:robustness}). With one curve for all horizons
the curve is flat, $+0.5$ and $-0.2$ points at the same levels: like the
seasonal profile, it is then close to the one-month effects, which are about
a ninth of the four-month ones.

\paragraph{How much the overlap structure matters.}
The random-effects analogue of two-way clustering, M3c, changes the
estimates themselves. Against M3 without the season-year effect, which has
the same mean terms, its crossed effects move the horizon effects down by
up to 2.9 points (at four months), the winter-minus-summer contrast by 0.8
points per month held, and they produce storage effects of $+3.5$ points
per month held at 20 below normal and $-1.3$ at 19 above, three to seven
times M3's. On simulated returns with no storage effect, M3c finds storage
effects of about $+3.4$ and $-3.9$ points per month held when storage follows
past prices more closely than in the data, and of $+0.7$ and $-0.6$ when it
follows them as in the data, while M3's own errors are smaller and of the
opposite sign (Table~\ref{tab:robustness}, Check~5).

\paragraph{Diagnostics.}
None of INLA's conditional predictive ordinates fails. The probability
integral transforms are hump-shaped: 64\% fall in the middle half of the
predictive distribution (63\% for winter delivery and 65\% for summer
delivery), against 50\% for a calibrated model. Without the winter-strip
shocks the hump is mostly winter delivery's, at 76\%. Given the returns it
overlaps with, a return is more predictable than M3 says, so its
leave-one-out predictions are too wide. An exact leave-one-out check, which
refits M3 without each of 32 returns, four for each season and horizon,
confirms INLA's predictive ordinates: the two sets of probability integral
transforms correlate at 0.998. The hump survives market variances that
change by era and a Student-$t$ settlement noise (Table~\ref{tab:coverage},
Panel~A), with 64\% and 67\% of the transforms in the middle half.

\subsection{Has the seasonal bias changed?}\label{sec:stability}

\begin{figure}[p]
  \centering
  \includegraphics[width=\textwidth]{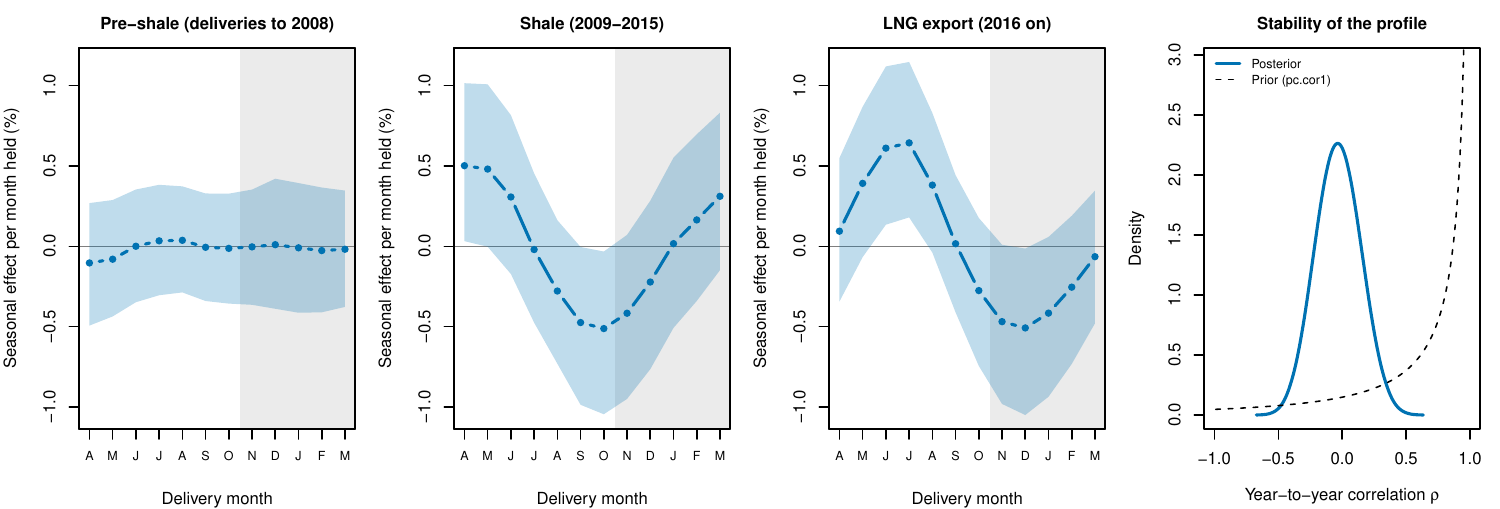}
  \caption{Seasonal premium profiles by era, from M3b. For each calendar month of delivery, the average of the year-specific seasonal effects over the delivery months of the pre-shale (to 2008), shale (2009--2015) and LNG-export (from 2016) eras: posterior mean and pointwise 95\% credible band from 4{,}000 joint posterior draws, in percent of log return per month held; winter delivery months (November--March) are shaded. Right: the posterior density of the year-to-year correlation $\rho$ of the seasonal profile, against its PC prior (dashed), whose base model $\rho = 1$ is a fixed profile.}
  \label{fig:eras}
\end{figure}

Letting each gas year have its own seasonal profile shows that the profile
is far from fixed. In M3b the posterior of the year-to-year correlation
$\rho$ has a median of $-0.03$ and a 95\% credible interval of $-0.37$ to 0.32
(Figure~\ref{fig:eras}, right panel). The prior puts probability 0.49 on
$\rho > 0.9$, close to a fixed profile; the posterior puts none there, and
the probability that $\rho$ exceeds 0.7 falls from 0.70 to essentially
zero. The seasonal premium therefore varies substantially from one gas year
to the next, with no detectable persistence. M3's season-year effect tells
the same story. Its standard deviation is 3.1\% (95\%: 2.1 to 4.3), and its
largest values pick out seasons in which the delivery months moved
together: the winters of 1995--96 ($+6.8\%$) and 2021--22 ($+6.6\%$), when
prices spiked, and the summer of 2001 ($-6.8\%$), when they collapsed.

This year-to-year variation does not add up to a clear change across eras.
Averaging M3b's year-specific profiles over the delivery months of each era
gives the profiles of Figure~\ref{fig:eras}. The pre-shale profile is
flat, between $-0.10$ and $+0.04$ points per month held, with no month's
95\% interval excluding zero. In the shale era deliveries from February to
June lie above the average month and those from August to December below
it, with the peak in April and the trough in October; in the LNG-export era
deliveries from May to August lie above it and those from October to
February below it, with the peak in July and the trough in December. These
two profiles swing between about $-0.5$ and $+0.5$ and between $-0.5$ and
$+0.6$ points per month held, and in each era the intervals of three months exclude
zero.
The winter-minus-summer contrast is $+0.01$ points per month held in the
pre-shale era (95\%: $-0.44$ to 0.45), $-0.03$ in the shale era ($-0.63$ to
0.56) and $-0.61$ in the LNG-export era ($-1.22$ to $-0.05$). No difference
between eras has a 95\% interval that excludes zero; the largest, between
the LNG-export and pre-shale eras ($-0.62$ points, $-1.37$ to 0.08), is
negative with posterior probability 0.96. M3b smooths each year's
profile, so its contrasts are shrunk toward zero, strongly so: in Check~7's
simulations, M3 with a smoothed profile recovers only about a quarter of the
true contrast (Appendix~\ref{app:robustness}). The era contrasts therefore serve to
compare the eras rather than to measure the level. The seasonal premium has
not changed detectably with shale gas or with LNG exports; it changes from
one year to the next.

Splitting the sample at January 2016 leads to the same conclusion for the
level of the premium. Fitted separately to the 1{,}026 returns on
deliveries before 2016 and to the 400 returns from 2016 on, M3 gives horizon
effects of $-1.2$, $-3.2$, $-4.4$ and $-5.0\%$ before and $+0.3$, $-1.2$,
$-2.8$ and $-3.9\%$ after. The premium after 2016 is closer to zero at every
horizon, but every difference has a 95\% interval that includes zero and is
at least $\pm 2.7$ points wide: the LNG-export era so far spans only 100
delivery months. The winter-minus-summer contrast is $-0.92$ points per
month held before 2016, with an interval that includes zero ($-2.13$ to
0.33), and $-2.20$ from 2016 ($-3.96$ to $-0.44$); their difference is
within its uncertainty ($-1.27$, $-3.41$ to 0.86). The storage curve is
about as steep before 2016, $+0.68$ and $-0.55$ points per month held at 20
points below and above normal storage, with intervals that just include
zero, and flatter above normal storage after, $+0.66$ and $-0.19$; the
differences between the periods are within their uncertainty.

\begin{figure}[p]
  \centering
  \includegraphics[width=\textwidth]{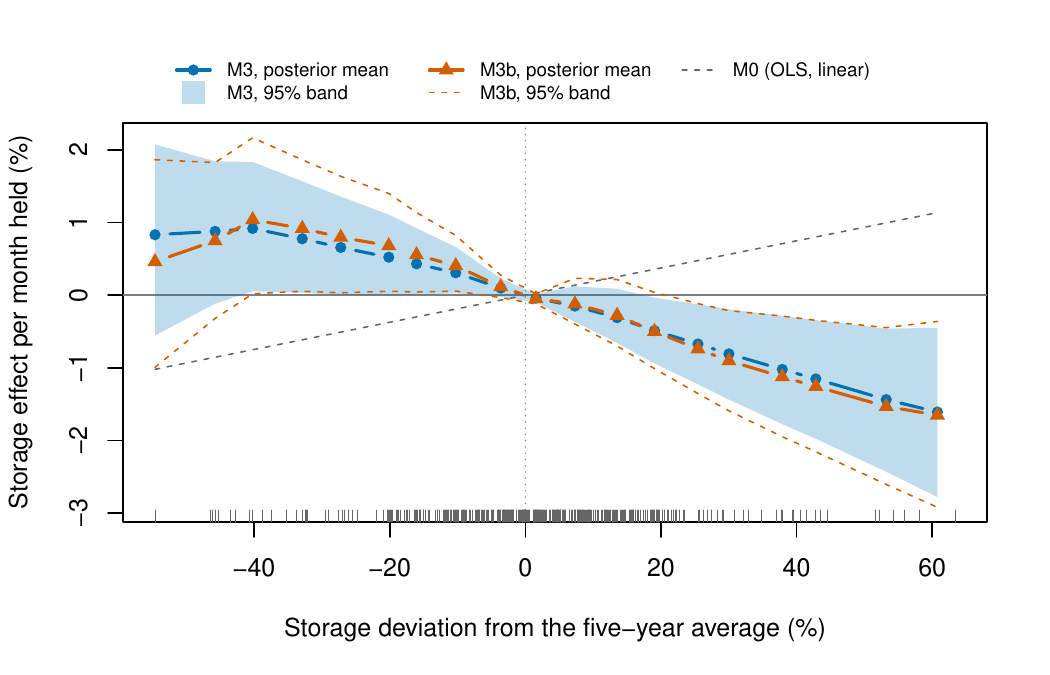}
  \caption{Posterior storage effect per month held, relative to normal storage: M3 (posterior mean and pointwise 95\% credible band, blue) and M3b, whose seasonal profile varies by gas year (mean and band, orange). The grey dashed line is M0's linear storage effect; ticks along the bottom mark the storage deviation on each sampling date.}
  \label{fig:storage}
\end{figure}

Allowing the seasonal profile to change leaves the storage curve in place
(Figure~\ref{fig:storage}). M3b's curve lies within 0.62 posterior standard
deviations of M3's at every storage level, a little steeper below normal
storage ($+0.68$ against $+0.52$ points per month held at 20 below), so the
storage curve is not absorbing seasonal variation, the misattribution that
\citelink{hevia2018}{Hevia, Petrella and Sola (2018)} warn about. These
results qualify the seasonal pattern found by models that treat returns as
independent (Figure~\ref{fig:seasonal}): once the overlap between returns
is modelled, about 60\% of it remains, as a premium per month held that
favours summer delivery, around which the premium varies widely from year
to year.

\subsection{Robustness}\label{sec:robustness}

Seven checks ask whether the conclusions depend on choices made along the
way, and Table~\ref{tab:horizon} compares the forms of the seasonal and
storage curves; the appendix reports them in full
(Tables~\ref{tab:robustness} to~\ref{tab:coverage}). The level of the
premium survives them. So does the seasonal contrast, provided the seasonal
effect is a rate per month held: with one curve for all horizons the
contrast changes sign, and with a separate curve for each horizon its
intervals include zero. The storage slope is the more fragile result: it
disappears with the monthly survey measure of storage, and below normal
storage its interval includes zero without the extreme months and on the
dates for which EIA's weekly figures were public.

\emph{Extreme months.} Without the February 2021 delivery month and those of
2022, the horizon effects are 0.21 to 0.26 posterior standard deviations
more negative, and the seasonal and storage effects barely move. Without the
29 delivery months that have a return beyond $\pm 50\%$, the intervals of
the horizon effects narrow by 9 to 17\%, the winter-minus-summer contrast
stays at $-1.23$ points per month held, and the storage effect below normal
storage shrinks by about a quarter, with an interval that now includes
zero.

\emph{Storage measurement.} With EIA's monthly survey of storage operators,
whose figures, given when they were published, are about two and a half or
three and a half months old on the sampling date, the storage curve is flat,
with intervals 7 to 20\% wider. The slope therefore rests on the timely weekly measure. That is consistent with a
stale measure attenuating the effect, but it leaves the storage effect less firmly
established than the seasonal one. On the 263 sampling dates from May 2002,
when EIA's weekly figures were public, the storage effect is $-0.41$ points
per month held above normal storage ($-0.80$ to $-0.03$), against $-0.49$ in
the full sample, and $+0.26$ below ($-0.28$ to 0.76), against $+0.52$. The
winter-minus-summer contrast barely moves, at $-1.22$.

\emph{Arithmetic returns.} Fitted to $e^r - 1$, the horizon effects shrink
by about the convexity term, to between $-0.3\%$ and $-1.6\%$, and none
of their intervals excludes zero; the winter-minus-summer contrast is $-1.27$ points per month
held, and its interval still excludes zero.

\emph{Priors.} Halving or doubling the scale of every PC prior moves no
effect by more than 0.02 posterior standard deviations. A flatter prior on
the year-to-year correlation of the seasonal profile lowers its posterior
median from $-0.03$ to $-0.06$ and moves the era contrasts of
Section~\ref{sec:stability} by less than 0.01 points.

\emph{Simulation.} On returns simulated from a random-walk price on the
sample's own dates, M3 recovers the horizon effects and a known seasonal
premium, and with heating-season volatility and no premium it finds the
convexity term and no seasonal premium, while the crossed effects of M3c
produce storage effects of about $+3.4$ and $-3.9$ points per month held
where there are none. When storage moves with past prices much more closely
than in the data, M3's storage curve tilts by 0.5 to 1.2 points per month
held, in the opposite direction to the slope in the data; with storage
calibrated to the data, its bias is under a quarter of a point.

\emph{Volatility and tails.} Market volatility differs widely across eras
of calendar time, from 18\% per square-root month in pre-shale winters to
11\% in shale-era ones (Table~\ref{tab:coverage}, Check~6). Letting it
differ makes the horizon effects 0.2 to 1.3 points more negative but leaves
the seasonal and storage effects where they were, and the log marginal
likelihood barely changes. A Student-$t$ settlement noise is not needed: its
degrees of freedom have a posterior median of 560.

\emph{Coverage.} In 200 simulations with Student-$t$ shocks, slightly
heavier-tailed than the data, volatility that changes from year to year and
a winter strip (Check~7), M3's 95\% intervals cover the true horizon effects
in 93 to 95\% of simulations and the true storage effects in 96 to 99\%,
against a Monte Carlo standard error of 1.5 points. When storage has no
effect, M3 finds one in 2 to 5\% of simulations, against 9\% with
Driscoll--Kraay, 18\% with two-way clustered and 60\% with naive standard
errors; when it has M3's effect, M3 detects it in 55 to 65\% and
Driscoll--Kraay in 16\%. For the seasonal contrast, M3's intervals cover
the true value in 97\% of simulations, with or without a seasonal premium,
and exclude zero in 78.5\% of those with M3's premium and 4.5\% of those
without, against 26.5\% and 7\% for Driscoll--Kraay. Without its
winter-strip shocks, M3 covers the true contrast in only 79\%; with a
smoothed profile, it shrinks the contrast by about three quarters.

\emph{Curves by horizon.} The form with one seasonal and one storage curve
for all horizons fits worse than the rates per month held
by WAIC and LPML, by 113 and 19, and hides both effects, putting winter
delivery above summer. One storage curve per horizon gives about the same
storage effects. One seasonal curve per horizon gives noisy profiles, with
every winter-minus-summer interval including zero, and fits worse by 29 in
WAIC and 19 in LPML.

\section{Pricing and hedging implications}\label{sec:pricing}

This section turns the posterior of M3 into quantities that traders,
hedgers and risk managers use (Table~\ref{tab:pricing}). Throughout, the
premium is the expected return of a long futures position held from the
sampling date to expiry. Studies that define it as the futures price minus
the expected spot price report the same quantity with the opposite sign.

\paragraph{The premium on the arithmetic scale.}
A log return understates the expected arithmetic return by about half its
variance, and for gas futures that convexity term is large. With each
posterior draw converted (Panel~A), the expected arithmetic return of a long
position, averaged over delivery months, is $-0.3\%$ at one month, $-1.0\%$
and $-1.1\%$ at two and three, and $-0.8\%$ at four. No 95\% interval
excludes zero, and the posterior probability that the premium is positive
lies between 0.20 and 0.39 (Panel~B). Most of the log-scale premium is
convexity: at four months, half the return variance, 3.8 points, offsets
most of the $-4.6\%$ log premium. M3 fitted to arithmetic returns gives the
same picture (Table~\ref{tab:robustness}).

\paragraph{What the premium averages over.}
Three sources of uncertainty enter these calculations. The season-year
effect shifts the returns of all the delivery months of one season of a
gas year; given it, the shocks of the holding period make the realized
return uncertain; and M3's effects and variances are themselves uncertain
given the data. The premium averages over the first two: $\mu$ leaves out
the season-year effect and $V$ includes its variance $\sigma_a^2$
(Table~\ref{tab:pricing}, notes), so $\pi$ is the expected return of a
contract whose season-year effect is not yet known on the sampling date,
which is the position of a hedger who buys then. The same $V$ enters the
hedge ratios below, because that effect is part of the hedger's risk. The
third source is the spread of the posterior draws, which the intervals
report. Conditioning on a season-year effect of zero instead would lower
every premium by $\tfrac12\sigma_a^2$, about 0.05 points with M3's
$\sigma_a$ of 3.1\%, and leave the winter-minus-summer gap unchanged. The
premium largely leaves out any seasonal drift common to all contracts, which
M3's market shocks take up (Section~\ref{sec:model}).

\paragraph{Seasonality.}
The seasonal premium carries over to the arithmetic scale. For winter
delivery the premium is $-0.5\%$ at one month and $-1.8\%$ to $-2.8\%$ at two
to four; for summer delivery it is close to zero, between $-0.4\%$ and
$+0.7\%$. Winter minus summer is $-0.4$, $-1.4$, $-2.4$ and $-3.6$ points at
one to four months; every 95\% interval excludes zero, only just at one and
two months, and 2\% of the posterior draws put winter above summer. Winter
contracts are the more volatile: market shocks are more volatile in the
heating season, 16.2\% against 13.2\% per square-root month in M3, as
\citelink{suenaga2008}{Suenaga, Smith and Williams (2008)} find for gas
futures, and only winter contracts carry the winter-strip shocks, so half the
variance of a winter contract is 0.1 to 0.8 points larger. That raises the
convexity term of its log return. M3's market shocks, which follow calendar
time, take up the seasonal part of the market's convexity term, but its
seasonal profile keeps that of the winter-strip shocks, which fall on
winter delivery only, and of the contract shocks
(Appendix~\ref{app:robustness}, Check~7). Each
delivery month therefore gets the market part of the convexity term of an
average month at its horizon, and its own winter-strip and contract parts;
giving it its own market part as well would credit winter delivery with
convexity that the market shocks have already taken out.

\paragraph{Dollars per contract and the market price of risk.}
At the entry prices of each era (Panel~C), a long position in a winter
contract bought two or three months before the delivery month loses, at the
posterior median, about \$890 to \$1{,}300 per 10{,}000-MMBtu contract in
the pre-shale era, \$730
to \$1{,}090 in the shale era and \$630 to \$940 in the LNG-export era,
when prices were lower, and about \$1{,}060 to \$1{,}420 at four months. A
summer contract costs its buyer little: less than \$300 either way across
horizons and eras. Every interval includes zero. These amounts are costs to
buyers, such as a utility hedging its winter purchases, and gains to
sellers, such as a producer. Dividing the drift of the futures price by its
volatility gives the market price of risk $\Theta$ of
Section~\ref{sec:theory}, the ratio \citelink{kolos2008}{Kolos and Ronn
(2008)} estimate for electricity, oil and gas, whose sign shows whether
futures are upward- or downward-biased predictors (Panel~D). It is negative
for winter delivery, between $-0.06$ and $-0.09$ per square-root month
($-0.19$ to $-0.32$ a year), largest in magnitude at one month, and close to
zero for summer delivery, with intervals that include zero. Winter futures
therefore tend to lie above the expected spot price, but not by enough to
establish it with $\Theta$ alone.

\paragraph{Hedge ratios.}
A mean--variance hedger that holds futures to expiry chooses
$h^* = 1 + \pi/(\gamma\sigma^2)$ if it hedges a purchase and
$h^* = 1 - \pi/(\gamma\sigma^2)$ if it hedges a sale, where $\pi$ is the
arithmetic premium, $\sigma^2$ the variance of the arithmetic return to
expiry, the lognormal variance with the month's own variance of the log
return (Table~\ref{tab:pricing}, notes), and $\gamma$ the risk aversion
(Section~\ref{sec:theory}). The values $\gamma = 2$, 5 and 10 are
illustrative: they span the coefficients of relative risk aversion common
in studies of portfolio choice and are not estimates of any hedger's
preferences. For summer delivery the premium leaves the posterior median
of $h^*$ close to one for every risk aversion and horizon: 0.91 to 1.03 for
a utility and 0.97 to 1.09 for a producer (Panel~E). For winter delivery
the posterior median of $h^*$ with $\gamma = 5$ is 0.90 to 0.93 for a
utility and 1.07 to 1.10 for a producer; with $\gamma = 2$ the utility's
falls to 0.75 to 0.83. The adjustment is largest at short horizons,
where the premium is large relative to the variance to expiry; it fades as
risk aversion rises; and every interval includes a full hedge. This is the
pattern \citelink{furio2020}{Furi\'o and Torr\'o (2020)} describe for
biased energy futures: hedgers with low or moderate risk aversion depart
from the minimum-variance hedge, while the most risk-averse hedge fully.

\paragraph{Storage.}
The storage curve adds a second dimension to these costs. Over four months,
storage 20 points above its five-year norm lowers the expected log return
by about 1.6 points and storage 20 points below raises it by about 1.8
(Table~\ref{tab:horizon}), so that a winter contract bought when storage is
high costs its buyer more, and one bought when storage is low less, than
the averages above. The slope rests on the weekly storage measure and
disappears with the monthly survey (Section~\ref{sec:robustness}).

\begin{figure}[p]
  \centering
  \includegraphics[width=\textwidth]{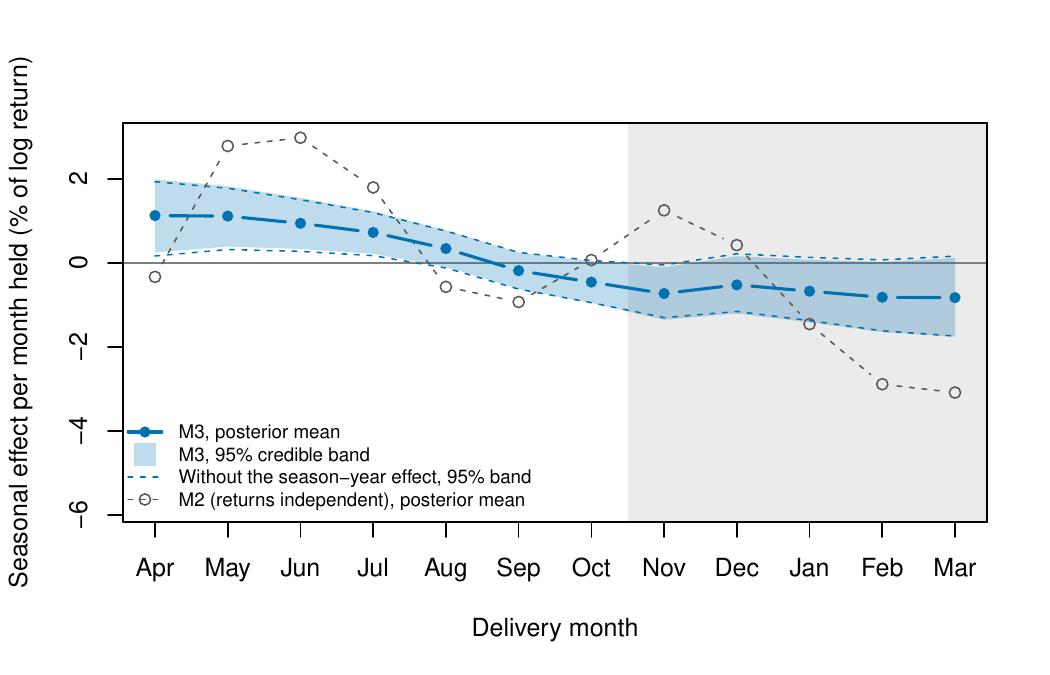}
  \caption{Posterior seasonal effect per month held: the deviation of each delivery month's expected log return from the average month, per month of the holding period, in percent. M3: posterior mean and pointwise 95\% credible band. Dashed: the 95\% band of M3 without the season-year effect. Grey: the posterior mean of M2, which treats the returns as independent. Winter delivery months (November--March) are shaded.}
  \label{fig:seasonal}
\end{figure}

\paragraph{Comparison with earlier estimates.}
\citelink{movassagh2005}{Movassagh and Modjtahedi (2005)} find NYMEX gas
futures 3 to 12 months ahead to be biased predictors of the spot price over
1990--2003, in the direction of normal backwardation: futures below the
expected spot price, a positive premium in our convention. Our estimates for
1994--2024 at one to four months, with the overlap between returns
modelled, have the opposite sign and, for an average delivery month, cannot
be told apart from zero on the arithmetic scale.
\citelink{chiouwei2006}{Chiou Wei and Zhu (2006)}, who treat the premium as
a latent state of a structural model, find it economically significant, at
3\% to 11\% of the spot price for contracts one month ahead, far larger in
size than ours. \citelink{shao2015}{Shao, Bhar and Colwell
(2015)} find a seasonal premium with two peaks a year, which rises with the
uncertainty of gas demand, in a three-factor model of the term
structure; the profile here has a single peak in April and May and a trough
in February and March (Figure~\ref{fig:seasonal}). For UK gas,
\citelink{hobaekhaff2008}{Hob{\ae}k Haff, Lindqvist and L{\o}land (2008)}
and \citelink{martinez2018}{Mart\'inez and Torr\'o (2018)} find forward and
futures prices above the expected spot price, so that UK long positions lose
on average, as Henry Hub longs do here.
\citelink{martinez2018}{Mart\'inez and Torr\'o}'s premia, futures minus spot
and so the negative of ours, rise from about 4\% at one month to 16\% at six
months in log terms, against 0.7\% at one month and 4.6\% at four for Henry
Hub, and they are larger and more volatile in winter (October--March in
their definition), so that UK longs fare worst in winter. Henry Hub has the
same seasonal ordering: on the arithmetic scale and in their convention, its
premium is 0.5\% to 2.8\% in winter and between $-0.7\%$ and $+0.4\%$ in
summer.

\section{Conclusion}\label{sec:conclusion}

Henry Hub futures bought one to four months before the delivery month and
held to expiry have been close to unbiased predictors of their final
settlement over the three decades to 2024, on average across delivery
months: log returns to long positions are negative, but most of the
shortfall is convexity, and on the arithmetic scale the interval of the premium of an
average delivery month excludes zero at no horizon. The premium depends on
the delivery month and on storage, as rates that accrue over the holding
period. Winter delivery earns less than summer delivery, by about 1.2 log
points per month held; treating overlapping returns as independent gives a
gap about 60\% larger, and forcing one seasonal profile on all horizons
hides it. The higher volatility of the heating season does not
explain the gap, since the model's market shocks take up the seasonal
part of the market's convexity term, and on the arithmetic scale, which
adds back the rest of it, winter contracts bought two to four months ahead
earn 1.4 to 3.6 points less than summer contracts. The seasonal premium varies
widely from year to year but has not changed detectably with shale gas or
LNG exports. Storage above its five-year norm goes with a lower premium and
storage below with a higher one, by about 1.6 to 1.75 log points over four
months for 20 points of storage, as the theory of storage predicts; the relation
is predictive rather than causal, and it rests on the timely weekly storage
measure.

For hedgers, hedging summer supply with futures has cost little on
average, an amount that cannot be told apart from zero. At the posterior
median, hedging winter supply has cost buyers about 1.8 to 2.8\% of the
contract's value at two to four months, roughly \$600 to \$1{,}400 per
contract, and a moderately risk-averse utility would hedge about 90 to 93\%
rather than all of its exposure; producers selling winter futures have been
on the receiving end, the more so when storage is high. The intervals of
these costs include zero, and those of the hedge ratios a full hedge. The
evidence is stronger for the gap between the seasons: the posterior
probability that winter contracts earn less than summer contracts is about
98\%.

The methodological lessons reach beyond gas. Overlapping futures returns
are the norm in studies of futures bias, and the way the overlap is handled
changes the estimates, not only their uncertainty. Treating the returns as
independent counts the same price moves up to four times, which leaves the
estimates consistent but makes them less precise. Crossed random effects for the
delivery month and the sampling date, the natural random-effects
counterpart of two-way clustering, rebuild the price levels and absorb their
correlation with any covariate that moves with prices, here storage.
Two-way clustering understates the uncertainty at long horizons. Modelling
the shared shocks of calendar time directly avoids these problems, at the
price of a richer variance structure. A premium that accrues over the
holding period should be modelled as a rate per month held: an effect
shared by all horizons is pinned to the shortest and least noisy one, and
here it hides both the seasonal and the storage premium. Smoothing priors
deserve a check by simulation: a random-walk prior on the delivery-month
profile, which looks harmless, shrinks the seasonal contrast by about three
quarters,
while thirty years of returns pin down twelve free month effects well. And
the dependence structure deserves a check against the predictive
distribution: the leave-one-out diagnostics show that a model without the
winter-strip shocks misses the joint moves of the winter contracts against
the summer ones, and modelling them widens the interval of the seasonal premium
by half, because those moves disturb the very comparison that measures
it.

Several limitations point to further work. The premium of an average
delivery month is small relative to its uncertainty, so the sample cannot
rule out premia of a few percent either way. The seasonal premium rests on
the posterior of the delivery-month profile and on WAIC; the marginal
likelihood, which charges the twelve month effects for their diffuse
prior, does not favour it, and neither a single rate for each season, which
the winter-strip shocks pull toward the autumn months, nor a separate
profile for each horizon can tell it from zero. The gap between winter and
summer is also measured over calendar time that the contracts share, so it
largely leaves out any seasonal drift common to all contracts, such as the
pattern by trading month that \citelink{ewald2022}{Ewald et al. (2022)}
find. The leave-one-out diagnostics leave a smaller hump, largest at three
months, which market variances that change by era and a Student-$t$ noise
do not remove; contract shocks whose variance rises toward expiry are a
natural refinement. The storage effect rests on one storage measure, which
was public only from May 2002, and its intervals touch zero below normal
storage; on the sampling dates since then the effect of low storage is half
as large, with an interval that includes zero. The results concern one market and positions held to
expiry. Rolled positions, hedging pressure from trader positions, the
winter--summer spread as a state variable, a storage curve that differs
between winter and summer delivery, and the European TTF market, with its
storage regulation after 2022, are natural extensions.

\section*{Data availability}
\dataavailability

\singlespacing

\section*{References}
\begin{list}{}{\setlength{\leftmargin}{1.5em}\setlength{\itemindent}{-1.5em}%
  \setlength{\itemsep}{2pt}\setlength{\parsep}{0pt}}
\small

\item \refentry{brennan1958} Brennan, M. J. (1958). The supply of storage. \emph{American Economic
  Review}, 48(1), 50--72.

\item \refentry{brittenjones2011} Britten-Jones, M., Neuberger, A., and Nolte, I. (2011). Improved
  inference in regression with overlapping observations. \emph{Journal of
  Business Finance \& Accounting}, 38(5--6), 657--683.

\item \refentry{cameron2011} Cameron, A. C., Gelbach, J. B., and Miller, D. L. (2011). Robust
  inference with multiway clustering. \emph{Journal of Business \& Economic
  Statistics}, 29(2), 238--249.

\item \refentry{chen2022} Chen, S.-H., Chiou-Wei, S.-Z., and Zhu, Z. (2022). Stochastic
  seasonality in commodity prices: The case of US natural gas.
  \emph{Empirical Economics}, 62(5), 2263--2284.

\item \refentry{chen2023} Chen, Y., Hartley, P. R., and Lan, Y. (2023). Temperature, storage, and
  natural gas futures prices. \emph{Journal of Futures Markets}, 43(4),
  549--575.

\item \refentry{chiouwei2006} Chiou Wei, S.-Z., and Zhu, Z. (2006). Commodity convenience yield and
  risk premium determination: The case of the U.S. natural gas market.
  \emph{Energy Economics}, 28(4), 523--534.

\item \refentry{considine2001} Considine, T. J., and Larson, D. F. (2001). Risk premiums on inventory
  assets: The case of crude oil and natural gas. \emph{Journal of Futures
  Markets}, 21(2), 109--126.

\item \refentry{driscoll1998} Driscoll, J. C., and Kraay, A. C. (1998). Consistent covariance matrix
  estimation with spatially dependent panel data. \emph{Review of Economics
  and Statistics}, 80(4), 549--560.

\item \refentry{ewald2022} Ewald, C.-O., Haugom, E., Lien, G., St{\o}rdal, S., and Wu, Y. (2022).
  Trading time seasonality in commodity futures: An opportunity for arbitrage
  in the natural gas and crude oil markets? \emph{Energy Economics}, 115,
  106324.

\item \refentry{fama1987} Fama, E. F., and French, K. R. (1987). Commodity futures prices: Some
  evidence on forecast power, premiums, and the theory of storage.
  \emph{Journal of Business}, 60(1), 55--73.

\item \refentry{furio2020} Furi\'o, D., and Torr\'o, H. (2020). Optimal hedging under biased energy
  futures markets. \emph{Energy Economics}, 88, 104750.

\item \refentry{garciamirantes2012} Garc\'ia Mirantes, A., Poblaci\'on, J., and Serna, G. (2012). The
  stochastic seasonal behaviour of natural gas prices. \emph{European
  Financial Management}, 18(3), 410--443.

\item \refentry{gorton2013} Gorton, G. B., Hayashi, F., and Rouwenhorst, K. G. (2013). The
  fundamentals of commodity futures returns. \emph{Review of Finance},
  17(1), 35--105.

\item \refentry{hansen1980} Hansen, L. P., and Hodrick, R. J. (1980). Forward exchange rates as
  optimal predictors of future spot rates: An econometric analysis.
  \emph{Journal of Political Economy}, 88(5), 829--853.

\item \refentry{hayashi1983} Hayashi, F., and Sims, C. A. (1983). Nearly efficient estimation of time
  series models with predetermined, but not exogenous, instruments.
  \emph{Econometrica}, 51(3), 783--798.

\item \refentry{hevia2018} Hevia, C., Petrella, I., and Sola, M. (2018). Risk premia and
  seasonality in commodity futures. \emph{Journal of Applied Econometrics},
  33(6), 853--873.

\item \refentry{hicks1939} Hicks, J. R. (1939). \emph{Value and Capital}. Oxford: Clarendon Press.

\item \refentry{hobaekhaff2008} Hob{\ae}k Haff, I., Lindqvist, O., and L{\o}land, A. (2008). Risk premium
  in the UK natural gas forward market. \emph{Energy Economics}, 30(5),
  2420--2440.

\item \refentry{hodges2010} Hodges, J. S., and Reich, B. J. (2010). Adding spatially-correlated
  errors can mess up the fixed effect you love. \emph{The American
  Statistician}, 64(4), 325--334.

\item \refentry{kaldor1939} Kaldor, N. (1939). Speculation and economic stability. \emph{Review of
  Economic Studies}, 7(1), 1--27.

\item \refentry{keynes1930} Keynes, J. M. (1930). \emph{A Treatise on Money}. London: Macmillan.

\item \refentry{kim2025} Kim, D. (2025). Term structure and risk premiums of commodity futures
  with linear regressions. \emph{Journal of Futures Markets}, 45(2),
  118--142.

\item \refentry{kolos2008} Kolos, S. P., and Ronn, E. I. (2008). Estimating the commodity market
  price of risk for energy prices. \emph{Energy Economics}, 30(2), 621--641.

\item \refentry{marechal2023} Mar\'echal, L. (2023). A tale of two premiums revisited. \emph{Journal
  of Futures Markets}, 43(5), 580--614.

\item \refentry{martinez2018} Mart\'inez, B., and Torr\'o, H. (2018). Analysis of risk premium in UK
  natural gas futures. \emph{International Review of Economics \& Finance},
  58, 621--636.

\item \refentry{modjtahedi2005} Modjtahedi, B., and Movassagh, N. (2005). Natural-gas futures: Bias,
  predictive performance, and the theory of storage. \emph{Energy
  Economics}, 27(4), 617--637.

\item \refentry{movassagh2005} Movassagh, N., and Modjtahedi, B. (2005). Bias and backwardation in
  natural gas futures prices. \emph{Journal of Futures Markets}, 25(3),
  281--308.

\item \refentry{mundlak1978} Mundlak, Y. (1978). On the pooling of time series and cross section
  data. \emph{Econometrica}, 46(1), 69--85.

\item \refentry{newey1987} Newey, W. K., and West, K. D. (1987). A simple, positive semi-definite,
  heteroskedasticity and autocorrelation consistent covariance matrix.
  \emph{Econometrica}, 55(3), 703--708.

\item \refentry{rue2005} Rue, H., and Held, L. (2005). \emph{Gaussian Markov Random Fields:
  Theory and Applications}. Boca Raton: Chapman \& Hall/CRC.

\item \refentry{rue2009} Rue, H., Martino, S., and Chopin, N. (2009). Approximate Bayesian
  inference for latent Gaussian models by using integrated nested Laplace
  approximations. \emph{Journal of the Royal Statistical Society, Series B},
  71(2), 319--392.

\item \refentry{shao2015} Shao, C., Bhar, R., and Colwell, D. B. (2015). A multi-factor model with
  time-varying and seasonal risk premiums for the natural gas market.
  \emph{Energy Economics}, 50, 207--214.

\item \refentry{shreve2004} Shreve, S. E. (2004). \emph{Stochastic Calculus for Finance II:
  Continuous-Time Models}. New York: Springer.

\item \refentry{simpson2017} Simpson, D., Rue, H., Riebler, A., Martins, T. G., and S{\o}rbye, S. H.
  (2017). Penalising model component complexity: A principled, practical
  approach to constructing priors. \emph{Statistical Science}, 32(1), 1--28.

\item \refentry{sorbye2014} S{\o}rbye, S. H., and Rue, H. (2014). Scaling intrinsic Gaussian Markov
  random field priors in spatial modelling. \emph{Spatial Statistics}, 8,
  39--51.

\item \refentry{sorbye2017} S{\o}rbye, S. H., and Rue, H. (2017). Penalised complexity priors for
  stationary autoregressive processes. \emph{Journal of Time Series
  Analysis}, 38(6), 923--935.

\item \refentry{stambaugh1999} Stambaugh, R. F. (1999). Predictive regressions. \emph{Journal of
  Financial Economics}, 54(3), 375--421.

\item \refentry{suenaga2008} Suenaga, H., Smith, A., and Williams, J. (2008). Volatility dynamics of
  NYMEX natural gas futures prices. \emph{Journal of Futures Markets},
  28(5), 438--463.

\item \refentry{working1949} Working, H. (1949). The theory of price of storage. \emph{American
  Economic Review}, 39(6), 1254--1262.

\end{list}

\clearpage
\begin{table}[p]
  \centering
  \caption{Descriptive statistics of realized log returns}
  \label{tab:descriptives}
  \begin{threeparttable}
\begin{tabular}{lrrrrr}
\toprule
Sample & Horizon & N & Mean (\%) & SD (\%) & Naive $t$\\
\midrule
All & 1 & 358 & $-$0.96 & 10.51 & $-$1.73\\
 & 2 & 357 & $-$3.31 & 18.75 & $-$3.33\\
 & 3 & 356 & $-$5.05 & 23.24 & $-$4.10\\
 & 4 & 355 & $-$5.99 & 26.88 & $-$4.20\\
\addlinespace
Winter delivery & 1 & 150 & $-$0.44 & 12.00 & $-$0.45\\
 & 2 & 149 & $-$5.18 & 21.20 & $-$2.98\\
 & 3 & 148 & $-$8.12 & 25.07 & $-$3.94\\
 & 4 & 148 & $-$9.32 & 28.27 & $-$4.01\\
\addlinespace
Summer delivery & 1 & 208 & $-$1.34 & 9.29 & $-$2.07\\
 & 2 & 208 & $-$1.96 & 16.71 & $-$1.69\\
 & 3 & 208 & $-$2.87 & 21.63 & $-$1.91\\
 & 4 & 207 & $-$3.61 & 25.65 & $-$2.02\\
\addlinespace
Pre-shale & 1 & 174 & $-$1.31 & 11.60 & $-$1.49\\
 & 2 & 173 & $-$3.12 & 20.82 & $-$1.97\\
 & 3 & 172 & $-$3.78 & 25.31 & $-$1.96\\
 & 4 & 171 & $-$3.24 & 28.77 & $-$1.47\\
\addlinespace
Shale & 1 & 84 & $-$1.86 & 7.16 & $-$2.38\\
 & 2 & 84 & $-$5.41 & 12.62 & $-$3.93\\
 & 3 & 84 & $-$8.72 & 16.65 & $-$4.80\\
 & 4 & 84 & $-$11.87 & 19.46 & $-$5.59\\
\addlinespace
LNG export & 1 & 100 & 0.39 & 10.82 & 0.36\\
 & 2 & 100 & $-$1.86 & 19.29 & $-$0.96\\
 & 3 & 100 & $-$4.16 & 24.13 & $-$1.72\\
 & 4 & 100 & $-$5.74 & 28.34 & $-$2.02\\
\bottomrule
\end{tabular}
\begin{tablenotes}[flushleft]
\footnotesize
\item \textit{Notes:} Realized log returns, in percent, of a long position in the futures contract for delivery month $d$, bought on the sampling date in month $d-k$ (horizon $k$) and held to final settlement, for deliveries from February 1994 to April 2024. Winter delivery is November to March and summer delivery April to October; the eras are by year of delivery: pre-shale to 2008, shale 2009--2015 and LNG export from 2016. N is the number of returns and SD their standard deviation. The naive $t$-statistic is the mean divided by SD$/\sqrt{N}$: it treats the returns as independent, which overlapping returns are not (Table~\ref{tab:baseline} allows for the overlap).
\end{tablenotes}
\end{threeparttable}

\end{table}

\begin{table}[p]
  \centering
  \footnotesize
  \caption{Baseline estimates (M0)}
  \label{tab:baseline}
  \begin{threeparttable}
\begin{tabular}{lrccc}
\toprule
 & & \multicolumn{3}{c}{Standard error [\textit{t}-statistic]}\\
\cmidrule(l){3-5}
 & Estimate & Naive & Driscoll--Kraay & Two-way clustered\\
\midrule
\multicolumn{5}{l}{\textit{Horizon effects}}\\
1 month & $-$1.00 & (1.08) & (0.64) & (0.57)\\
 & & [$-$0.92] & [$-$1.57] & [$-$1.76]\\
2 months & $-$3.38 & (1.08) & (1.29) & (1.01)\\
 & & [$-$3.13] & [$-$2.62] & [$-$3.36]\\
3 months & $-$5.18 & (1.08) & (1.93) & (1.24)\\
 & & [$-$4.77] & [$-$2.69] & [$-$4.17]\\
4 months & $-$6.13 & (1.09) & (2.47) & (1.43)\\
 & & [$-$5.63] & [$-$2.48] & [$-$4.28]\\
\addlinespace
\multicolumn{5}{l}{\textit{Delivery-month effects, per month held}}\\
January & $-$1.44 & (0.82) & (1.49) & (1.71)\\
 & & [$-$1.75] & [$-$0.97] & [$-$0.84]\\
February & $-$2.88 & (0.84) & (1.24) & (1.57)\\
 & & [$-$3.44] & [$-$2.33] & [$-$1.83]\\
March & $-$3.08 & (0.86) & (1.50) & (1.82)\\
 & & [$-$3.58] & [$-$2.06] & [$-$1.69]\\
April & $-$0.33 & (0.86) & (1.30) & (1.60)\\
 & & [$-$0.39] & [$-$0.26] & [$-$0.21]\\
May & 2.78 & (0.84) & (1.06) & (1.29)\\
 & & [3.29] & [2.62] & [2.15]\\
June & 2.98 & (0.82) & (1.09) & (1.32)\\
 & & [3.62] & [2.73] & [2.25]\\
July & 1.78 & (0.81) & (1.01) & (1.16)\\
 & & [2.20] & [1.76] & [1.53]\\
August & $-$0.60 & (0.81) & (0.97) & (1.10)\\
 & & [$-$0.73] & [$-$0.62] & [$-$0.54]\\
September & $-$0.96 & (0.80) & (1.28) & (1.51)\\
 & & [$-$1.20] & [$-$0.75] & [$-$0.63]\\
October & 0.05 & (0.81) & (1.43) & (1.70)\\
 & & [0.06] & [0.04] & [0.03]\\
November & 1.25 & (0.79) & (1.16) & (1.34)\\
 & & [1.57] & [1.08] & [0.93]\\
December & 0.45 & (0.85) & (1.25) & (1.43)\\
 & & [0.53] & [0.36] & [0.31]\\
\addlinespace
\multicolumn{5}{l}{\textit{Storage, per month held}}\\
Storage deviation (per 10 points) & 0.19 & (0.14) & (0.32) & (0.25)\\
 & & [1.37] & [0.59] & [0.75]\\
\addlinespace
\multicolumn{5}{l}{\textit{Seasonal contrast and joint tests}}\\
Winter minus summer & $-$1.95 & (0.51) & (1.12) & (1.03)\\
 & & [$-$3.86] & [$-$1.75] & [$-$1.90]\\
Month effects all zero ($\chi^2_{11}$), $p$-value & & $<$0.001 & 0.038 & 0.185\\
Horizon effects all equal ($\chi^2_{3}$), $p$-value & & 0.005 & 0.039 & --\\
\bottomrule
\end{tabular}
\begin{tablenotes}[flushleft]
\footnotesize
\item \textit{Notes:} OLS estimates of M0 on 1,426 held-to-expiry log returns of Henry Hub futures, 358 delivery months from February 1994 to April 2024. Horizon effects are the expected log return at each horizon for an average delivery month with storage at its five-year average. Delivery-month effects are per month held (their regressors are multiplied by the time to expiry), as deviations from the average month, and sum to zero. Winter minus summer is the average November--March effect minus the average April--October effect, per month held. Estimates and standard errors are in percent; the storage effect is per 10 points of storage deviation and month held. Standard errors in parentheses, $t$-statistics in brackets. Driscoll--Kraay: sampling date as the time index, Bartlett kernel with lag 4. Two-way clustered: by delivery month (358 clusters) and sampling date (363 clusters). The joint tests are Wald $\chi^2$ tests that the eleven free month effects are zero and that the four horizon effects are equal. The two-way clustered covariance matrix is not positive semi-definite: it has 2 negative eigenvalues, in directions that compare horizon effects. Each clustered standard error shown is valid on its own, but the matrix cannot be used to compare horizons (--). $R^2 = 0.048$; residual standard error 20.4\%.
\end{tablenotes}
\end{threeparttable}

\end{table}

\begin{table}[p]
  \centering
  \small
  \caption{Model comparison and posterior summaries of the main model (M3)}
  \label{tab:m3}
  \begin{threeparttable}
\begin{tabular}{lrrrr}
\toprule
\multicolumn{5}{l}{\textit{A. Model comparison}}\\
 & WAIC & $p_{\mathrm{WAIC}}$ & LPML & Log marg.\ lik.\\
\midrule
Horizon effects only & $-$8,919.6 & 680 & 3,812.6 & 2,187.5\\
+ seasonal effect & $-$9,035.3 & 693 & 3,829.0 & 2,077.6\\
+ storage curve & $-$9,048.3 & 692 & 3,833.8 & 2,045.2\\
+ season-year effect (M3) & $-$9,014.4 & 688 & 3,828.1 & 2,050.9\\
\midrule
\multicolumn{5}{l}{\textit{B. Posterior summaries of M3 (\%)}}\\
 & Mean & SD & 2.5\% & 97.5\%\\
\midrule
\multicolumn{5}{l}{Horizon effects}\\
\quad 1 month & $-$0.74 & 0.63 & $-$1.97 & 0.51\\
\quad 2 months & $-$2.60 & 1.19 & $-$4.93 & $-$0.26\\
\quad 3 months & $-$3.85 & 1.90 & $-$7.57 & $-$0.14\\
\quad 4 months & $-$4.55 & 2.63 & $-$9.71 & 0.60\\
\addlinespace
\multicolumn{5}{l}{Seasonal and storage effects}\\
\quad Winter minus summer, per month held & $-$1.23 & 0.50 & $-$2.21 & $-$0.23\\
\quad Storage, deviation $-$20.1, per month held & 0.52 & 0.27 & $-$0.00 & 1.11\\
\quad Storage, deviation +19.0, per month held & $-$0.49 & 0.23 & $-$0.94 & $-$0.04\\
\addlinespace
\multicolumn{5}{l}{Standard deviations}\\
\quad Season-year effect & 3.11 & 0.56 & 2.12 & 4.31\\
\quad Market shocks, November--March & 16.17 & 0.84 & 14.59 & 17.88\\
\quad Market shocks, April--October & 13.21 & 0.48 & 12.30 & 14.18\\
\quad Winter-strip shocks, November--March & 6.86 & 0.83 & 5.41 & 8.67\\
\quad Winter-strip shocks, April--October & 2.56 & 0.38 & 1.88 & 3.37\\
\quad Contract shocks, winter delivery & 1.79 & 0.14 & 1.54 & 2.07\\
\quad Contract shocks, summer delivery & 0.47 & 0.17 & 0.20 & 0.84\\
\quad Settlement noise & 0.78 & 0.09 & 0.63 & 0.98\\
\quad Storage curve & 0.51 & 0.45 & 0.08 & 1.73\\
\bottomrule
\end{tabular}
\begin{tablenotes}[flushleft]
\footnotesize
\item \textit{Notes:} 1,426 held-to-expiry log returns of Henry Hub futures, 358 delivery months from February 1994 to April 2024. Panel A adds M3's mean terms one at a time. Every model shares M3's overlap structure: market, winter-strip and contract shocks on calendar segments, with separate precisions for the market and winter-strip shocks of November--March and April--October segments and for the contract shocks of winter and summer delivery, and settlement noise. WAIC (lower is better) and LPML, the sum of the log conditional predictive ordinates (higher is better), are leave-one-out criteria; with overlapping returns they partly measure how well a left-out return is predicted from the returns it overlaps with, so they compare only models with the same overlap structure. Because INLA integrates over the hyperparameters numerically, WAIC and LPML vary by up to about 9 and 2 points between identical refits, so smaller differences are not meaningful; the log marginal likelihood varies by less than 0.1. The log marginal likelihood is higher for the better model. Panel B gives M3's posterior means, standard deviations and 95\% credible intervals, in percent: horizon effects for an average delivery month at normal storage; the average winter (November--March) month effect minus the average summer (April--October) one and the storage curve relative to normal storage at the storage groups nearest $\pm 20$ points, both per month held (the seasonal and storage curves are multiplied by the time to expiry); and the standard deviations, those of the segment shocks per square-root month.
\end{tablenotes}
\end{threeparttable}

\end{table}

\begin{table}[p]
  \centering
  \footnotesize
  \renewcommand{\arraystretch}{0.98}
  \caption{Pricing and hedging implications}
  \label{tab:pricing}
  \begin{threeparttable}
\begin{tabular}{l*{4}{c}}
\toprule
 & 1 month & 2 months & 3 months & 4 months\\
\midrule
\multicolumn{5}{l}{\textit{A. Premium on the arithmetic scale (\%)}}\\
Winter (November--March) & $-$0.48 & $-$1.80 & $-$2.57 & $-$2.82\\
 & [$-$1.73, 0.80] & [$-$4.29, 0.76] & [$-$6.51, 1.58] & [$-$8.23, 2.91]\\
Summer (April--October) & $-$0.11 & $-$0.42 & $-$0.13 & 0.73\\
 & [$-$1.34, 1.15] & [$-$2.69, 1.96] & [$-$3.77, 3.72] & [$-$4.35, 6.15]\\
All delivery months & $-$0.26 & $-$0.99 & $-$1.15 & $-$0.76\\
 & [$-$1.49, 0.98] & [$-$3.27, 1.37] & [$-$4.75, 2.62] & [$-$5.74, 4.52]\\
Winter $-$ summer & $-$0.38 & $-$1.39 & $-$2.45 & $-$3.57\\
 & [$-$0.74, $-$0.00] & [$-$2.70, $-$0.01] & [$-$4.70, $-$0.06] & [$-$6.79, $-$0.17]\\
\addlinespace
\multicolumn{5}{l}{\textit{B. Posterior probability that the premium is positive}}\\
Winter (November--March) & 0.23 & 0.08 & 0.11 & 0.16\\
Summer (April--October) & 0.44 & 0.36 & 0.47 & 0.61\\
All delivery months & 0.34 & 0.20 & 0.28 & 0.39\\
Winter $-$ summer & 0.02 & 0.02 & 0.02 & 0.02\\
\addlinespace
\multicolumn{5}{l}{\textit{C. Premium per 10,000-MMBtu contract (\$), at the era's entry prices}}\\
\multicolumn{5}{l}{Pre-shale (deliveries 1994--2008)}\\
\quad Winter (\$4.95) & $-$229 & $-$890 & $-$1,301 & $-$1,418\\
 & [$-$828, 382] & [$-$2,122, 378] & [$-$3,295, 798] & [$-$4,133, 1,461]\\
\quad Summer (\$4.57) & $-$47 & $-$197 & $-$89 & 260\\
 & [$-$603, 521] & [$-$1,235, 885] & [$-$1,759, 1,670] & [$-$2,070, 2,761]\\
\multicolumn{5}{l}{Shale (2009--2015)}\\
\quad Winter (\$4.16) & $-$187 & $-$734 & $-$1,086 & $-$1,244\\
 & [$-$678, 313] & [$-$1,754, 316] & [$-$2,762, 677] & [$-$3,630, 1,293]\\
\quad Summer (\$3.84) & $-$37 & $-$153 & $-$50 & 295\\
 & [$-$488, 426] & [$-$1,009, 743] & [$-$1,466, 1,447] & [$-$1,743, 2,475]\\
\multicolumn{5}{l}{LNG export (from 2016)}\\
\quad Winter (\$3.55) & $-$155 & $-$631 & $-$944 & $-$1,057\\
 & [$-$562, 260] & [$-$1,504, 268] & [$-$2,398, 585] & [$-$3,091, 1,105]\\
\quad Summer (\$3.14) & $-$40 & $-$146 & $-$55 & 200\\
 & [$-$437, 367] & [$-$858, 596] & [$-$1,178, 1,133] & [$-$1,374, 1,884]\\
\addlinespace
\multicolumn{5}{l}{\textit{D. Market price of risk (per $\sqrt{\text{month}}$)}}\\
Winter (November--March) & $-$0.092 & $-$0.084 & $-$0.071 & $-$0.056\\
 & [$-$0.312, 0.127] & [$-$0.202, 0.031] & [$-$0.182, 0.039] & [$-$0.165, 0.053]\\
Summer (April--October) & $-$0.030 & $-$0.026 & $-$0.007 & 0.012\\
 & [$-$0.262, 0.202] & [$-$0.148, 0.097] & [$-$0.119, 0.106] & [$-$0.097, 0.121]\\
All delivery months & $-$0.056 & $-$0.050 & $-$0.034 & $-$0.017\\
 & [$-$0.280, 0.167] & [$-$0.166, 0.066] & [$-$0.141, 0.073] & [$-$0.121, 0.087]\\
\bottomrule
\end{tabular}
\begin{tablenotes}[flushleft]
\footnotesize
\item \textit{Notes:} The premium is the expected arithmetic return of a long futures position held from the sampling date to expiry, $\exp(\mu + \tfrac12 V^{*}) - 1$, at normal storage, computed for each of 20,000 joint posterior samples of M3 and each delivery month, and averaged over the months of each season. $\mu$ is the horizon effect plus the delivery month's seasonal effect per month held times its average time to expiry, and $V$ is M3's variance of the return given the mean terms (Section~\ref{sec:model}), whose market and winter-strip shocks have one variance in November--March and another in April--October, at the month's average time to expiry and its average share in November--March. $V$ includes the variance of the season-year effect, which $\mu$ leaves out, so the premium averages over season-year effects. $V^{*}$ is $V$ with its market part replaced by that part's average over the twelve delivery months, because M3's market shocks take up the seasonal part of the market's convexity term while its seasonal profile keeps that of the winter-strip and contract shocks (Section~\ref{sec:pricing}). Panels A, C and D give posterior medians and 95\% credible intervals; for winter $-$ summer, Panel B gives the probability that the winter premium is the larger. Between rebuilds of the analysis, which refit M3 and redraw the samples, the medians move by up to about 0.05 points and the interval bounds by up to about 0.2. Panel C averages, over the era's returns in the season at each horizon, 10,000 MMBtu times the futures price on the sampling date times the premium of the return's delivery month: the expected gain of a long position per contract, a cost to the buyer when negative. In brackets, the mean of those futures prices over the four horizons (\$/MMBtu). Panel D gives the market price of risk $\Theta$, the drift of the futures price per month divided by its volatility per square-root month, $(\mu + \tfrac12 V_p^{*}) / \sqrt{V_p \tau}$, where $V_p$ is the part of $V$ from the market, winter-strip and contract shocks, $V_p^{*}$ the same part of $V^{*}$, and $\tau$ the time to expiry in months (Section~\ref{sec:pricing}); multiply by $\sqrt{12}$ for annual units.
\end{tablenotes}
\end{threeparttable}

\end{table}

\begin{table}[p]
  \centering
  \footnotesize
  \addtocounter{table}{-1}
  \renewcommand{\theHtable}{\arabic{table}.continued}  %
  \caption{Pricing and hedging implications (continued)}
  \begin{threeparttable}
\begin{tabular}{l*{4}{c}}
\toprule
 & 1 month & 2 months & 3 months & 4 months\\
\midrule
\multicolumn{5}{l}{\textit{E. Optimal hedge ratio of a utility, $h^*$ (a producer's is $2 - h^*$)}}\\
\multicolumn{5}{l}{Winter (November--March)}\\
\quad $\gamma = 2$ & 0.77 & 0.75 & 0.78 & 0.83\\
 & [0.16, 1.36] & [0.37, 1.09] & [0.40, 1.11] & [0.43, 1.15]\\
\quad $\gamma = 5$ & 0.91 & 0.90 & 0.91 & 0.93\\
 & [0.66, 1.14] & [0.75, 1.04] & [0.76, 1.05] & [0.77, 1.06]\\
\quad $\gamma = 10$ & 0.95 & 0.95 & 0.96 & 0.97\\
 & [0.83, 1.07] & [0.87, 1.02] & [0.88, 1.02] & [0.89, 1.03]\\
\multicolumn{5}{l}{Summer (April--October)}\\
\quad $\gamma = 2$ & 0.93 & 0.91 & 0.97 & 1.03\\
 & [0.17, 1.66] & [0.47, 1.33] & [0.56, 1.34] & [0.64, 1.37]\\
\quad $\gamma = 5$ & 0.97 & 0.96 & 0.99 & 1.01\\
 & [0.67, 1.26] & [0.79, 1.13] & [0.82, 1.14] & [0.85, 1.15]\\
\quad $\gamma = 10$ & 0.99 & 0.98 & 0.99 & 1.01\\
 & [0.83, 1.13] & [0.89, 1.07] & [0.91, 1.07] & [0.93, 1.07]\\
\bottomrule
\end{tabular}
\begin{tablenotes}[flushleft]
\footnotesize
\item \textit{Notes:} A utility that must buy gas at delivery buys $h$ futures at the sampling date and holds them to expiry. Minimizing the mean plus $\gamma/2$ times the variance of its cost gives $h^* = 1 + \pi / (\gamma \sigma^2)$, where $\pi$ is the premium on the arithmetic scale (Panel A), $\sigma^2$ the variance of the arithmetic return to expiry and $\gamma$ the risk aversion per unit of notional (Section~\ref{sec:pricing}). A producer that sells gas at delivery and sells futures has $h^* = 1 - \pi / (\gamma \sigma^2)$, the mirror image. Both are computed for each of 20,000 joint posterior samples of M3 and each delivery month, with $\sigma^2 = (e^{V} - 1)(1 + \pi)^2$, the variance of the arithmetic return when the log return is normal with M3's variance $V$ and the expected gross return is $1 + \pi$ (as in the notes to Panels A--D), and averaged over the months of each season; posterior medians and 95\% credible intervals.
\end{tablenotes}
\end{threeparttable}

\end{table}

\clearpage

\begin{figure}[p]
  \centering
  \includegraphics[width=\textwidth]{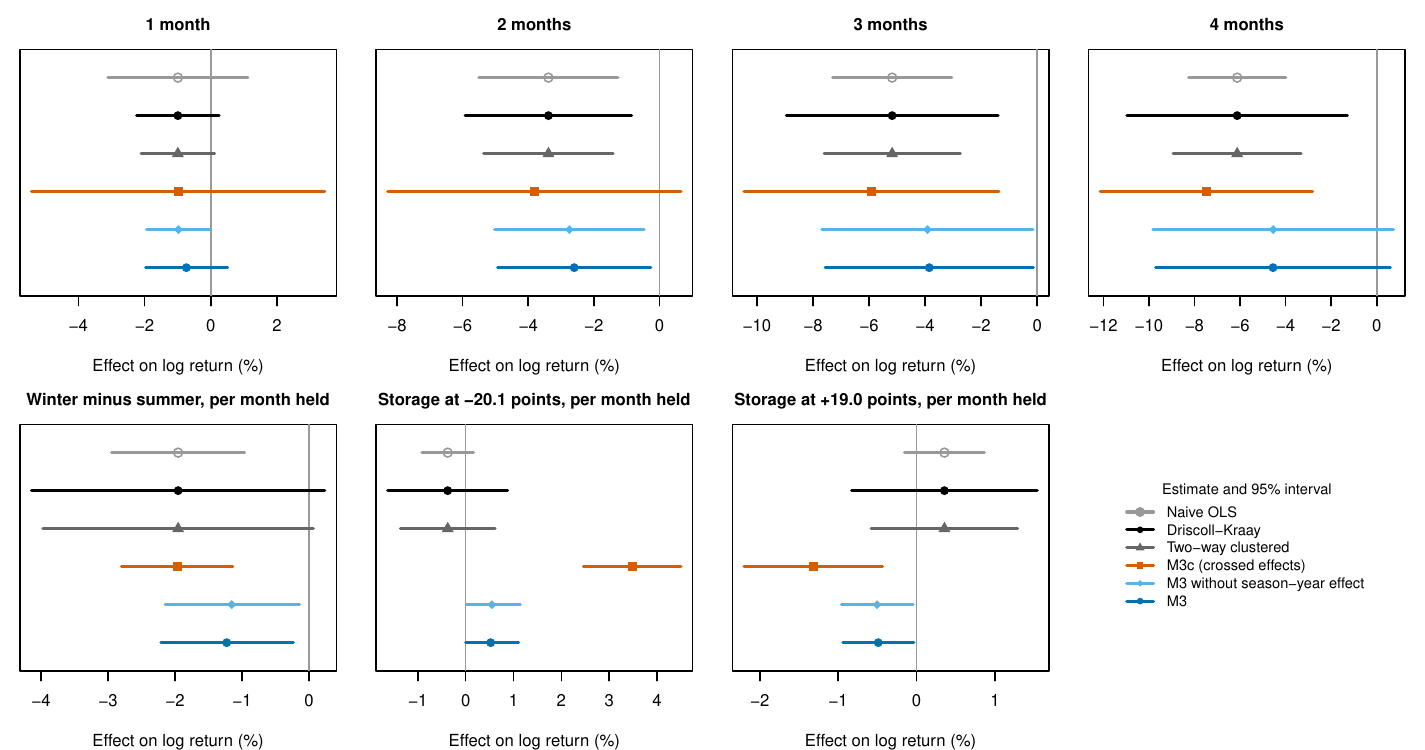}
  \caption{Estimates and 95\% intervals for the key effects, in percent. Naive OLS, Driscoll--Kraay and two-way clustered: M0 with its three covariance matrices (estimate $\pm 1.96$ standard errors). M3c (crossed delivery-month and sampling-date effects), M3 without the season-year effect, and M3: posterior means with 2.5\% and 97.5\% quantiles. Horizon effects are for an average delivery month at normal storage; winter minus summer is the average November--March month effect minus the average April--October one; the storage effects are relative to normal storage, at the storage groups nearest $\pm 20$ points (M0: its linear effect at the same deviations); the seasonal and storage effects are per month held.}
  \label{fig:inference}
\end{figure}

\clearpage
\appendix
\renewcommand{\thetable}{A\arabic{table}}
\renewcommand{\theHtable}{A\arabic{table}}
\setcounter{table}{0}

\section{Robustness checks}\label{app:robustness}

Seven checks ask whether the conclusions depend on choices made along the
way. The first five are in Table~\ref{tab:robustness}. Its Panel~A reports,
for the main model M3 and for each refit, the effects of Figure~\ref{fig:inference}: the expected
log return at each horizon for an average delivery month at normal storage,
and, per month held, the winter-minus-summer contrast and the storage effect
about 20 points below and above normal storage. Panel~B reports the
simulation. Table~\ref{tab:horizon} compares the forms of the seasonal and
storage curves, and Table~\ref{tab:coverage} reports the other two checks,
on the variance structure: refits with changing volatility and heavier tails
(Check~6), and the coverage of the intervals in simulations with fat tails,
changing volatility and a winter strip (Check~7).

\paragraph{Extreme months.}
Extreme months do not drive the conclusions. Without the February 2021
delivery month and those of 2022, the horizon effects are
0.21 to 0.26 posterior standard deviations more negative, and the seasonal
and storage effects barely move. Without the 29 delivery months that have a
return beyond $\pm 50\%$ (M4), the horizon effects move by at most 0.44
standard deviations and their intervals narrow by 9 to 17\%. The
winter-minus-summer contrast does not move ($-1.23$ points per month held),
and the storage effect above normal storage stays at $-0.48$, while the one
below shrinks by about a quarter, to $+0.40$, with an interval that now
includes zero.

\paragraph{Storage measurement.}
Measuring storage with EIA's monthly survey of all storage operators, at
the end of the third or fourth month before that of the sampling date (lags
3 and 4), instead of the weekly series removes the storage slope: the curve
is flat, within 0.31 points per month held of zero at 20 points either side
of normal storage, with intervals 7 to 20\% wider. The survey then describes
storage about two and a half or three and a half months before the sampling
date, so a slope that depends on current storage would be attenuated; but
the storage effect rests on the weekly measure. The seasonal contrast does not
change, and the horizon effects move by at most 0.12 posterior standard
deviations. The two- and three-month effects stay borderline: in M3 and
with the lag-4 survey both intervals just exclude zero, and with the lag-3
survey the three-month one just includes it.

EIA's weekly figures have a limit of their own: they were public only from
May 2002 (Section~\ref{sec:data}). One more refit of M3, not shown in the
table, therefore keeps the 263 sampling dates from then on and their
1{,}042 returns. The storage effect above normal storage holds, at $-0.41$
points per month held ($-0.80$ to $-0.03$) against $-0.49$ in the full
sample. The one below is half as large, $+0.26$ ($-0.28$ to 0.76) against
$+0.52$, so the part of the curve below normal storage leans on the earlier
years. The winter-minus-summer contrast is $-1.22$ ($-2.32$ to $-0.11$).

\paragraph{Arithmetic returns.}
On arithmetic returns, $e^{r}-1$, the seasonal and storage conclusions do
not change: the winter-minus-summer contrast is $-1.27$ points per month
held, its interval still excluding zero, and the storage effects are
$+0.83$ and $-0.44$, with intervals that touch and include zero. The
horizon effects shrink by about the convexity term, to between $-0.3$ and
$-1.6\%$, and none of their intervals excludes zero. The negative premium in log returns is thus mostly convexity, which
Section~\ref{sec:pricing} takes up.

\paragraph{Priors.}
The priors do not drive the conclusions. Halving or doubling the scale $u$
of every PC prior in M3 moves no effect by more than 0.02 posterior standard
deviations. With a flatter prior on the year-to-year correlation $\rho$ of
the seasonal profile in M3b (prior median 0.53 instead of 0.89), the
posterior median of $\rho$ falls from $-0.03$ to $-0.06$, and the eras'
winter-minus-summer contrasts and the differences between them move by less
than 0.01 points.

\paragraph{Simulation.}
The simulation supports the choice of M3. Returns are simulated on the
sample's sampling dates and expiries from a random-walk log price, with a
storage series that has no effect on them, five times in each of four
designs and 20 times in a fifth; five simulations show the size of large
biases, not coverage, which Check~7 measures. With no premium (the first, third and
fifth designs), M3's horizon effects average within 0.6 points of zero, and
118 of their 120 intervals cover it. With M2's seasonal profile as the true
premium, M3 recovers the winter-minus-summer contrast ($-1.74$ points per
month held on average, against a true $-1.98$) in all five simulations. In
the fourth design the market is more volatile in November--March, as in M3,
and the futures price has no premium on the arithmetic scale, so the true
log effects are the convexity term: $-0.6$ to $-4.0$ points at the four
horizons and $-0.20$ points per month held for winter minus summer. M3's
intervals cover all of them, so the heating-season volatility does not
produce the seasonal premium of the data. Its winter-minus-summer intervals
also cover zero, and its posterior means average $+0.17$: M3 assigns the
seasonal part of the market's convexity term to its market shocks, as
Check~7 shows. M3c, with crossed delivery-month
and sampling-date effects, finds storage effects of about $+3.4$ and $-3.9$
points per month held where there are none, with one or two of five
intervals covering zero, and its horizon intervals miss zero in up to two
of five simulations.

In the first two designs, storage tracks past prices much more closely than
in the data: the price changes of the current and past 18 months explain
73\% of its variation, against 42\% in the data. There M3 is far less
affected than M3c, but not immune: its storage curve tilts from about
$-0.5$ points per month held at 20 points below normal storage to $+1.2$ at
20 above, the opposite of the slope in the data, and three of the five
intervals at $+20$ cover zero. Both curves arise because storage moves with
past prices (high storage after prices fall). When storage is built instead
from an independent price path, M3's storage effects lie within 1.1 points
of zero with every interval covering it, and M3c's within 2.3. Storage that
responds to past price shocks is predetermined but not strictly exogenous,
and models that pool information across overlapping returns, as generalized
least squares does, need strict exogeneity (\citelink{hansen1980}{Hansen
and Hodrick, 1980}; \citelink{hayashi1983}{Hayashi and Sims, 1983}).

The fifth design measures this bias in the data. In the data, storage
moves with price changes gradually: little in the month of the change, most
three to four months later, and not at all after a year and a half. In the
fifth design, simulated storage responds to the simulated price changes in
the same way, and an AR(1) process with the data's persistence supplies the
rest. It matches the data's standard deviation (18 points) and first-order
autocorrelation (0.91, against 0.92). M3's storage effect is then $-0.10$
points per month held at 20 below normal storage and $+0.19$ at 20 above,
and 39 of the 40 intervals cover zero. Compared with the same returns paired
with storage from an independent price path, M3's bias is $-0.23$ and
$+0.12$ points (standard errors 0.08 and 0.11), 0.9 and 0.5 posterior
standard deviations, and opposite in sign to the slope in the data:
correcting for it would steepen that slope.

OLS needs only that storage be known on the sampling date, but it can have the
small-sample bias of predictive regressions (\citelink{stambaugh1999}{Stambaugh, 1999}). In the fifth
design its storage effects average $-0.38$ and $+0.38$ points per month
held, as large as M0's estimates in the data ($-0.38$ and $+0.36$;
Figure~\ref{fig:inference}). But 20 simulations measure that average poorly
(standard error 0.19) and the 200 of Check~7 show no bias
(Table~\ref{tab:coverage}, Panel~C), so it cannot be taken to explain M0's
estimates. M3c still finds storage effects of $+0.7$ and $-0.6$ points, its intervals
covering zero in only 9 and 10 of the 20 simulations, and its horizon
intervals cover zero in 13 to 20 of them. That storage curve is a fifth to
a half of M3c's in the data ($+3.5$ and $-1.3$), so the fifth design misses
part of what drives it. A likely part is storage's closer link to the
expiring contract's price, which a single simulated price path cannot
reproduce: a 10\% one-month return moves storage a month later by $-1.9$
points in the data, against $-0.8$ in the design. The bias that storage's
link to past prices gives M3 runs against the slope in the data and cannot
produce it.

\paragraph{Curves by horizon.}
Table~\ref{tab:horizon} compares M3 with two other forms of the seasonal
and storage curves, each otherwise identical to M3. With one curve for all horizons,
both curves stay close to their
one-month values, whose returns are the least noisy: winter minus summer is
$+2.61$ points (0.38 to 4.84) and the storage effects $+0.47$ and $-0.20$
at every horizon. This form fits worse than M3 by 113 in WAIC and 19 in
LPML; its log marginal likelihood is higher by 14, about what the diffuse
prior of the twelve month effects alone gives it
(Section~\ref{sec:results_main}). With one storage curve per horizon, the
storage effects at each horizon are close to M3's (at four months $+1.97$
and $-1.81$ points, against $+1.75$ and $-1.64$); WAIC and LPML improve by
119 and 22 and the log marginal likelihood falls by 96, a comparison that
the curves' four unpenalized straight-line parts make hard to read. With one
seasonal curve per horizon, 44 free month effects, the profiles are noisy:
winter minus summer is $+1.36$ points at one month ($-1.09$ to 3.80) and
between $-4.68$ and $-2.54$ at two to four months, every interval including
zero, with a four-minus-one-month difference of $-6.0$ ($-13.9$ to 1.9).
This form fits worse than M3 by 29 in WAIC and 19 in LPML, and its log
marginal likelihood, which counts its extra diffuse parameters, is lower by
277. M3's rates per month held are also the form
that the theory of Section~\ref{sec:theory} implies for a premium that accrues
over the holding period.

\paragraph{Volatility and tails.}
Market volatility changes over time, but letting it do so does not change
the conclusions (Table~\ref{tab:coverage}, Panel~A). With separate market
variances for the heating season and the rest of the year in each era of
calendar time (before 2009, 2009--2015 and from 2016), the market standard
deviation is 17.9\% per square-root month in pre-shale winters and 14.6\% in
the rest of those years, 11.3\% and 10.2\% in the shale era, and 17.0\% and
13.2\% from 2016. The seasonal contrast ($-1.23$ points per month held) and
the storage effects ($+0.52$ and $-0.47$) barely move, while the horizon
effects are 0.2 to 1.3 points more negative, so that the intervals of those at two to
four months all exclude zero. The fit does not improve: the log marginal
likelihood rises by only 0.4, LPML falls by 1.5 and WAIC rises by 48. With
Student-$t$ settlement noise, the degrees of freedom have a posterior median
of 560 (95\%: 73 to 4{,}869), so the noise is Gaussian in all but name; no
effect moves by more than 0.01 points, and the log marginal likelihood falls
by 5.0. WAIC and LPML, which move in opposite directions, by 123 and 97
points, are unreliable for this likelihood. Neither refit changes the
probability integral transforms much: 64\% and 67\% of them fall in the
middle half, against 64\% in M3.

\paragraph{Coverage.}
Check~7 asks how M3's inference fares when the data are less tidy than its
assumptions, and how it compares with OLS and its standard errors
(Table~\ref{tab:coverage}, Panels~B and~C). Returns are simulated 200 times
in each of two designs on the sample's own dates, expiries and delivery
months. The price shocks, the winter-strip shocks and each delivery month's
contract shocks are Student-$t$ with six degrees of freedom, which makes the
returns' kurtosis a little higher than the data's at every horizon (6.0
against 5.3 at one month); the market and winter-strip volatility is M3's
by calendar season times a factor for each calendar year, lognormal with a
standard deviation of 0.3 in logs; storage is calibrated to the data as in
Check~5; and the mean log return is the convexity term plus, in the first
design, M3's seasonal profile and a linear storage effect with M3's slope,
both per month held. The true seasonal contrast is the premium's plus the
convexity term of the winter-strip and contract shocks, which M3 keeps in
its profile. Each sample is fitted with M3, with M0 and, for comparison,
with two variants of M3, one without its winter-strip shocks and one with a
smoothed seasonal profile.

The horizon effects are recovered with little bias: M3's are 0.03 to 0.25
points too high, a tenth of their root mean squared error or less. M3's
intervals cover them in 93 to 95\% of simulations and Driscoll--Kraay's in
94 to 96\%, while two-way clustered intervals cover them in only 72\% at
four months and naive ones in 57\%. For the storage effect, M3's intervals
cover the truth in 96 to 99\% of simulations, and its root mean squared
error is a fifth to a quarter of OLS's (0.18 to 0.22 against 0.96 and 0.97
points per month held). Without a storage effect, M3's intervals exclude
zero in 2 to 5\%, Driscoll--Kraay's in 9\%, two-way clustered ones in 18\%
and naive ones in 60\%; with M3's effect, M3's exclude zero in 55 to 65\%
and Driscoll--Kraay's in 16\%.

For the seasonal contrast M3's bias is small: on average $-1.45$ points per
month held against a true $-1.42$, and $-0.22$ against a true $-0.19$, the
convexity term of the winter-strip and contract shocks, without a seasonal
premium; that is a twentieth of the estimate's standard deviation. Its
intervals cover the true value in 97\% of simulations in both designs and
exclude zero in 78.5\% of those with M3's premium and in 4.5\% of those
without. Driscoll--Kraay's intervals cover the true value in 94\%, but they
are two and a half times as wide and exclude zero in only 26.5\% of the
simulations with a premium. OLS's estimate of the contrast is biased by
$-0.17$ points per month held, because it includes the seasonal part of the
market's convexity term, which M3 assigns to its market shocks. Three
further sets of 36 simulations without a premium show where the convexity
term goes. When only the market's volatility is seasonal, M3's contrast
averages $-0.00$ (Monte Carlo standard error 0.03), although the convexity
term adds $-0.17$ points per month held to the contrast; when the
winter-strip shocks carry the seasonality, it averages $-0.21$ (0.08)
against the $-0.19$ that their convexity term adds; and with both, $-0.20$
(0.08) against $-0.19$. M3's market shocks thus take up the seasonal part of the
market's convexity term, while its profile keeps that of the winter-strip
and contract shocks (Section~\ref{sec:pricing}). Without its winter-strip
shocks, M3's intervals for the contrast are a third narrower and cover the
truth in only 79\% of the simulations in both designs, while its horizon and
storage intervals still cover at about the nominal rate. With a smoothed
profile, M3's estimate averages $-0.33$ against the
true $-1.42$, a shrinkage of about three quarters, and its intervals cover
the truth in 4\% of the simulations with a premium; hence the free month
effects of M3 (Section~\ref{sec:methods}).

\begin{landscape}
\begin{table}
  \centering
  \fontsize{7.5}{8.75}\selectfont
  \setlength{\abovecaptionskip}{0pt}%
  \caption{Robustness checks}
  \label{tab:robustness}
  \begin{threeparttable}
\begin{tabular}{l*{7}{c}}
\toprule
 & \multicolumn{4}{c}{Horizon effects} & \multicolumn{3}{c}{Per month held}\\
\cmidrule(lr){2-5}\cmidrule(lr){6-8}
 & 1 month & 2 months & 3 months & 4 months & Winter $-$ summer & Storage, $-20$ & Storage, $+20$\\
\midrule
\multicolumn{8}{l}{\textit{A. Main model and Checks 1--4}}\\
\quad M3 & $-$0.74 & $-$2.60 & $-$3.85 & $-$4.55 & $-$1.23 & 0.52 & $-$0.49\\
\quad\quad 1,426 returns & [$-$1.97, 0.51] & [$-$4.93, $-$0.26] & [$-$7.57, $-$0.14] & [$-$9.71, 0.60] & [$-$2.21, $-$0.23] & [$-$0.00, 1.11] & [$-$0.94, $-$0.04]\\
\addlinespace[0.1em]
\multicolumn{8}{l}{Check 1: extreme months}\\
\quad Without Feb.\ 2021 and all of 2022 & $-$0.90 & $-$2.89 & $-$4.27 & $-$5.11 & $-$1.21 & 0.49 & $-$0.48\\
\quad\quad 1,374 returns & [$-$2.09, 0.31] & [$-$5.18, $-$0.60] & [$-$7.93, $-$0.61] & [$-$10.19, $-$0.03] & [$-$2.22, $-$0.18] & [$-$0.05, 1.08] & [$-$0.94, $-$0.03]\\
\quad M4: without 29 extreme months & $-$1.01 & $-$2.76 & $-$3.93 & $-$4.57 & $-$1.23 & 0.40 & $-$0.48\\
\quad\quad 1,310 returns & [$-$2.03, 0.02] & [$-$4.86, $-$0.66] & [$-$7.31, $-$0.54] & [$-$9.28, 0.14] & [$-$2.20, $-$0.26] & [$-$0.19, 0.99] & [$-$0.94, $-$0.02]\\
\addlinespace[0.1em]
\multicolumn{8}{l}{Check 2: storage measurement}\\
\quad Monthly survey storage, lag 3 & $-$0.70 & $-$2.46 & $-$3.62 & $-$4.22 & $-$1.23 & $-$0.13 & $-$0.20\\
\quad\quad 1,426 returns & [$-$1.94, 0.55] & [$-$4.80, $-$0.12] & [$-$7.35, 0.11] & [$-$9.39, 0.94] & [$-$2.22, $-$0.23] & [$-$0.75, 0.45] & [$-$0.71, 0.25]\\
\quad Monthly survey storage, lag 4 & $-$0.76 & $-$2.66 & $-$3.96 & $-$4.70 & $-$1.27 & $-$0.31 & 0.04\\
\quad\quad 1,426 returns & [$-$1.99, 0.49] & [$-$5.00, $-$0.32] & [$-$7.69, $-$0.24] & [$-$9.87, 0.46] & [$-$2.25, $-$0.27] & [$-$0.98, 0.35] & [$-$0.48, 0.56]\\
\addlinespace[0.1em]
\multicolumn{8}{l}{Check 3: arithmetic returns}\\
\quad Arithmetic returns & $-$0.28 & $-$1.15 & $-$1.62 & $-$1.63 & $-$1.27 & 0.83 & $-$0.44\\
\quad\quad 1,426 returns & [$-$1.53, 1.00] & [$-$3.56, 1.26] & [$-$5.47, 2.22] & [$-$6.97, 3.71] & [$-$2.28, $-$0.26] & [$-$0.00, 1.83] & [$-$1.17, 0.26]\\
\addlinespace[0.1em]
\multicolumn{8}{l}{Check 4: priors}\\
\quad PC priors, $u = 0.25$ & $-$0.74 & $-$2.60 & $-$3.85 & $-$4.55 & $-$1.23 & 0.52 & $-$0.49\\
\quad\quad 1,426 returns & [$-$1.96, 0.50] & [$-$4.93, $-$0.27] & [$-$7.56, $-$0.14] & [$-$9.70, 0.59] & [$-$2.21, $-$0.24] & [0.00, 1.11] & [$-$0.94, $-$0.04]\\
\quad PC priors, $u = 1$ & $-$0.74 & $-$2.60 & $-$3.85 & $-$4.55 & $-$1.23 & 0.52 & $-$0.49\\
\quad\quad 1,426 returns & [$-$1.97, 0.51] & [$-$4.94, $-$0.26] & [$-$7.58, $-$0.13] & [$-$9.71, 0.61] & [$-$2.21, $-$0.23] & [$-$0.00, 1.11] & [$-$0.94, $-$0.03]\\
\midrule
\multicolumn{8}{l}{\textit{B. Check 5: simulated returns}}\\
\addlinespace[0.1em]
\multicolumn{8}{l}{No premium, no seasonality; storage moves with past prices}\\
\quad M3 & 0.21 (5/5) & 0.20 (5/5) & 0.32 (5/5) & 0.58 (5/5) & 0.23 (5/5) & $-$0.53 (4/5) & 1.17 (3/5)\\
\quad M3c & 0.23 (5/5) & 0.09 (5/5) & 0.11 (5/5) & 0.21 (3/5) & $-$0.04 (5/5) & 3.38 (2/5) & $-$3.90 (1/5)\\
\addlinespace[0.1em]
\multicolumn{8}{l}{M2's seasonal profile as the true premium (winter minus summer $-$1.98 per month held); storage moves with past prices}\\
\quad M3 & 0.21 (5/5) & 0.20 (5/5) & 0.32 (5/5) & 0.57 (5/5) & $-$1.74 (5/5) & $-$0.53 (4/5) & 1.17 (3/5)\\
\quad M3c & 0.23 (5/5) & 0.09 (5/5) & 0.11 (5/5) & 0.21 (3/5) & $-$2.02 (5/5) & 3.38 (2/5) & $-$3.90 (1/5)\\
\addlinespace[0.1em]
\multicolumn{8}{l}{No premium, no seasonality; storage from an independent price path}\\
\quad M3 & 0.18 (5/5) & 0.07 (5/5) & 0.10 (5/5) & 0.26 (5/5) & 0.23 (5/5) & 0.30 (5/5) & 0.36 (5/5)\\
\quad M3c & 0.19 (5/5) & 0.01 (5/5) & $-$0.03 (4/5) & 0.03 (3/5) & $-$0.04 (5/5) & 1.02 (3/5) & 0.15 (5/5)\\
\addlinespace[0.1em]
\multicolumn{8}{l}{No premium on the arithmetic scale; market volatility higher in November--March}\\
\quad M3 & $-$0.34 (5/5) & $-$1.49 (5/5) & $-$2.51 (5/5) & $-$3.39 (5/5) & 0.17 (5/5) & $-$0.45 (5/5) & 0.87 (3/5)\\
\quad M3c & $-$0.17 (5/5) & $-$1.07 (5/5) & $-$1.80 (5/5) & $-$2.46 (4/5) & $-$0.08 (5/5) & 3.65 (2/5) & $-$4.27 (0/5)\\
\addlinespace[0.1em]
\multicolumn{8}{l}{No premium, no seasonality; storage calibrated to the data}\\
\quad M3 & $-$0.01 (20/20) & $-$0.18 (20/20) & $-$0.38 (18/20) & $-$0.49 (20/20) & $-$0.05 (19/20) & $-$0.10 (20/20) & 0.19 (19/20)\\
\quad M3c & 0.04 (20/20) & 0.03 (18/20) & $-$0.02 (15/20) & 0.03 (13/20) & 0.09 (13/20) & 0.68 (9/20) & $-$0.64 (10/20)\\
\bottomrule
\end{tabular}
\begin{tablenotes}[flushleft]
\scriptsize
\item \textit{Notes:} Panel A: posterior means and, below them, 95\% credible intervals, in percent of log return (Check 3: arithmetic return). Horizon effects are for an average delivery month at normal storage; winter minus summer is the average November--March month effect minus the average April--October one, and the storage effects are relative to normal storage, at each fit's storage group nearest $\pm 20$ points, both per month held. Check 4's refit of M3b is reported in the text. Panel B: M3 and M3c (crossed delivery-month and sampling-date effects) fitted to simulated returns, 5 times in each of the first four designs and 20 times in the last; each cell gives the mean estimate and, in parentheses, the number of intervals covering the true value, which is zero unless the heading gives one. Storage has no effect in any design. In the seasonal-volatility design the true log effects are the convexity term: horizon effects of $-$0.57 to $-$3.96 and winter minus summer $-$0.20 per month held.
\end{tablenotes}
\end{threeparttable}

\end{table}
\end{landscape}

\begin{table}[p]
  \centering
  \scriptsize
  \caption{Seasonal and storage effects by horizon}
  \label{tab:horizon}
  \begin{threeparttable}
\begin{tabular}{l*{4}{c}}
\toprule
 & 1 month & 2 months & 3 months & 4 months\\
\midrule
\multicolumn{5}{l}{\textit{A. Winter minus summer (\% of log return)}}\\
M3: per month held & $-$0.46 & $-$1.69 & $-$2.91 & $-$4.13\\
 & [$-$0.83, $-$0.09] & [$-$3.03, $-$0.32] & [$-$5.23, $-$0.56] & [$-$7.43, $-$0.79]\\
One curve, all horizons & 2.61 & 2.61 & 2.61 & 2.61\\
 & [0.38, 4.84] & [0.38, 4.84] & [0.38, 4.84] & [0.38, 4.84]\\
Seasonal curve by horizon & 1.36 & $-$2.54 & $-$4.49 & $-$4.68\\
 & [$-$1.09, 3.80] & [$-$7.20, 2.11] & [$-$11.40, 2.41] & [$-$13.41, 4.05]\\
\addlinespace
\multicolumn{5}{l}{\textit{B. Storage at $-$20.1 points, relative to normal storage (\%)}}\\
M3: per month held & 0.20 & 0.72 & 1.24 & 1.75\\
 & [$-$0.00, 0.42] & [$-$0.00, 1.52] & [$-$0.00, 2.62] & [$-$0.00, 3.72]\\
One curve, all horizons & 0.47 & 0.47 & 0.47 & 0.47\\
 & [$-$1.68, 2.63] & [$-$1.68, 2.63] & [$-$1.68, 2.63] & [$-$1.68, 2.63]\\
Storage curve by horizon & 0.59 & 0.72 & 1.43 & 1.97\\
 & [$-$0.62, 1.81] & [$-$0.50, 1.96] & [0.09, 2.80] & [0.41, 3.55]\\
\addlinespace
\multicolumn{5}{l}{\textit{C. Storage at +19.0 points (\%)}}\\
M3: per month held & $-$0.18 & $-$0.67 & $-$1.16 & $-$1.64\\
 & [$-$0.35, $-$0.01] & [$-$1.29, $-$0.05] & [$-$2.22, $-$0.08] & [$-$3.16, $-$0.12]\\
One curve, all horizons & $-$0.20 & $-$0.20 & $-$0.20 & $-$0.20\\
 & [$-$2.10, 1.79] & [$-$2.10, 1.79] & [$-$2.10, 1.79] & [$-$2.10, 1.79]\\
Storage curve by horizon & $-$0.34 & $-$0.89 & $-$1.40 & $-$1.81\\
 & [$-$1.46, 0.77] & [$-$2.04, 0.24] & [$-$2.66, $-$0.16] & [$-$3.25, $-$0.38]\\
\midrule
 & WAIC & LPML & Log marginal & CPO\\
 & & & likelihood & failures\\
\midrule
\multicolumn{5}{l}{\textit{D. Fit}}\\
M3: per month held & $-$9,014.4 & 3,828.1 & 2,050.9 & 0\\
One curve, all horizons & $-$8,901.6 & 3,809.3 & 2,065.1 & 0\\
Seasonal curve by horizon & $-$8,985.3 & 3,809.4 & 1,773.6 & 0\\
Storage curve by horizon & $-$9,133.6 & 3,850.6 & 1,954.9 & 0\\
\bottomrule
\end{tabular}
\begin{tablenotes}[flushleft]
\footnotesize
\item \textit{Notes:} Posterior means and 95\% credible intervals at each horizon, in percent of log return. M3's seasonal and storage curves are per month held: multiplied by each return's time to expiry, here the horizon's average (Section~\ref{sec:data}). One curve for all horizons makes both curves the same at every horizon; one seasonal (storage) curve per horizon estimates that curve separately for each horizon, the four with one shared precision, and keeps M3's other curve. Winter minus summer is the average November--March month effect minus the average April--October one; the storage effects are relative to normal storage, at the storage groups nearest $\pm 20$ points. Panel D: WAIC (lower is better), LPML (the sum of the log conditional predictive ordinates) and the log marginal likelihood (both higher is better), and the number of failed predictive ordinates, as in Table~\ref{tab:m3}.
\end{tablenotes}
\end{threeparttable}

\end{table}

\begin{landscape}
\begin{table}
  \centering
  \footnotesize
  \setlength{\abovecaptionskip}{0pt}
  \caption{Volatility, tails and coverage}
  \label{tab:coverage}
  \begin{threeparttable}
\begin{tabular}{l*{7}{c}}
\toprule
 & \multicolumn{4}{c}{Horizon effects} & \multicolumn{3}{c}{Per month held}\\
\cmidrule(lr){2-5}\cmidrule(lr){6-8}
 & 1 month & 2 months & 3 months & 4 months & W $-$ S & Storage $-20$ & Storage $+20$\\
\midrule
\multicolumn{8}{l}{\textit{A. Check 6: refits of M3}}\\
M3 & $-$0.74 & $-$2.60 & $-$3.85 & $-$4.55 & $-$1.23 & 0.52 & $-$0.49\\
 & [$-$1.97, 0.51] & [$-$4.93, $-$0.26] & [$-$7.57, $-$0.14] & [$-$9.71, 0.60] & [$-$2.21, $-$0.23] & [$-$0.00, 1.11] & [$-$0.94, $-$0.04]\\
Market variance by era and season & $-$0.94 & $-$3.15 & $-$4.75 & $-$5.82 & $-$1.23 & 0.52 & $-$0.47\\
 & [$-$2.07, 0.23] & [$-$5.38, $-$0.90] & [$-$8.34, $-$1.16] & [$-$10.79, $-$0.83] & [$-$2.21, $-$0.25] & [0.01, 1.09] & [$-$0.91, $-$0.02]\\
Student-$t$ settlement noise & $-$0.74 & $-$2.60 & $-$3.85 & $-$4.54 & $-$1.23 & 0.52 & $-$0.49\\
 & [$-$1.97, 0.50] & [$-$4.93, $-$0.26] & [$-$7.57, $-$0.13] & [$-$9.70, 0.61] & [$-$2.21, $-$0.23] & [$-$0.01, 1.09] & [$-$0.94, $-$0.04]\\
\addlinespace
\multicolumn{8}{l}{\textit{B. Check 7: coverage of the 95\% intervals in 200 simulations (\%; Monte Carlo standard error 1.5 points at 95\%)}}\\
\multicolumn{8}{l}{With M3's seasonal profile and storage slope}\\
\quad M3 & 95 & 93 & 94 & 93 & 97 & 96 & 96\\
\quad M3 without winter-strip shocks & 94 & 93 & 94 & 95 & 79 & 95 & 96\\
\quad OLS, naive & 100 & 92 & 73 & 57 & 53 & 41 & 41\\
\quad OLS, Driscoll--Kraay & 96 & 94 & 94 & 94 & 94 & 91 & 91\\
\quad OLS, two-way clustered & 96 & 90 & 80 & 72 & 87 & 82 & 82\\
\multicolumn{8}{l}{Without them (the convexity term only)}\\
\quad M3 & 95 & 94 & 94 & 94 & 97 & 96 & 99\\
\quad M3 without winter-strip shocks & 94 & 93 & 94 & 95 & 79 & 95 & 96\\
\quad OLS, naive & 100 & 92 & 73 & 57 & 53 & 41 & 41\\
\quad OLS, Driscoll--Kraay & 96 & 94 & 94 & 94 & 94 & 91 & 91\\
\quad OLS, two-way clustered & 96 & 90 & 80 & 72 & 87 & 82 & 82\\
\addlinespace
\multicolumn{8}{l}{\textit{C. Check 7: mean error, estimate minus true value (points)}}\\
\multicolumn{8}{l}{With M3's seasonal profile and storage slope}\\
\quad M3 & 0.03 & 0.09 & 0.16 & 0.23 & $-$0.02 & $-$0.05 & 0.05\\
\quad M3 without winter-strip shocks & 0.03 & 0.09 & 0.16 & 0.23 & $-$0.04 & $-$0.06 & 0.06\\
\quad OLS & $-$0.02 & $-$0.01 & $-$0.03 & $-$0.03 & $-$0.17 & $-$0.00 & 0.00\\
\multicolumn{8}{l}{Without them (the convexity term only)}\\
\quad M3 & 0.04 & 0.11 & 0.18 & 0.25 & $-$0.02 & $-$0.02 & 0.02\\
\quad M3 without winter-strip shocks & 0.04 & 0.11 & 0.18 & 0.25 & $-$0.04 & $-$0.03 & 0.03\\
\quad OLS & $-$0.01 & $-$0.01 & $-$0.03 & $-$0.04 & $-$0.17 & $-$0.00 & 0.00\\
\bottomrule
\end{tabular}
\begin{tablenotes}[flushleft]
\footnotesize
\item \textit{Notes:} Panel A: posterior means and 95\% credible intervals, in percent of log return, as in Table~\ref{tab:robustness}. Panels B and C: returns simulated on the sample's own design with Student-$t$ price, winter-strip and contract shocks (6 degrees of freedom), M3's market and winter-strip volatility by calendar season times a random factor for each year, M3's contract volatility and storage calibrated to the data; in the first design the true premium is M3's seasonal profile and a linear storage effect with M3's slope, both per month held; in the second there is none. The true horizon effects include the convexity term; the true seasonal contrast is the premium's plus the convexity term of the winter-strip and contract shocks, which M3 keeps in its profile, while it assigns the seasonal part of the market's to its market shocks. OLS is M0 with the standard errors of Table~\ref{tab:baseline} (estimate $\pm 1.96$ standard errors), which share its estimate, so Panel C has one OLS row.
\end{tablenotes}
\end{threeparttable}

\end{table}
\end{landscape}

\end{document}